\documentclass[
    aps,
    prd,
    reprint,
    superscriptaddress,
    amsmath,
    amssymb,
    letterpaper
]{revtex4-2}

\usepackage{graphicx}
\usepackage[caption=false]{subfig}
\usepackage{bm}
\usepackage{dcolumn}
\usepackage[colorlinks=true,linkcolor=blue,citecolor=blue,urlcolor=blue]{hyperref}

\usepackage{orcidlink}

\graphicspath{{arxiv/figures/}}

\begin{document}


\title{
Regular black holes as exact vacuum solutions
in mixed scalar-\boldmath{\texorpdfstring{$f(R)$}{f(R)}} gravity
}



\author{Álvaro García-Cutillas\,\orcidlink{0009-0003-5884-1830}}

\email[Contact author: ]{agcg6@alu.ua.es}

\affiliation{
Departamento de F\'isica,
Universidad de Alicante,
Campus de San Vicente del Raspeig,
E-03690 Alicante, Spain
}


\author{Ernesto Contreras\,\orcidlink{0000-0001-9265-4965}}

\email[Contact author: ]{ernesto.contreras@ua.es}

\affiliation{
Departamento de F\'isica,
Universidad de Alicante,
Campus de San Vicente del Raspeig,
E-03690 Alicante, Spain
}


\author{Pedro Bargueño\,\orcidlink{0000-0001-5453-9042}}

\email[Contact author: ]{pedro.bargueno@ua.es}

\affiliation{
Departamento de F\'isica,
Universidad de Alicante,
Campus de San Vicente del Raspeig,
E-03690 Alicante, Spain
}

\makeatletter
\AtBeginDocument{%
    \renewcommand{\bibsection}{%
        \par
        \onecolumngrid@push
        \vspace{12pt}
        \noindent\makebox[\textwidth][c]{%
            \rule{0.48\textwidth}{0.4pt}%
        }%
        \par
        \nobreak
        \vspace{12pt}
        \onecolumngrid@pop
    }%
}
\makeatother


\begin{abstract}

Regular black holes are useful models to explore how singularities may be avoided. Establishing a theoretical framework in which these geometries are admitted as exact solutions is an important step towards understanding their dynamical properties. When interpreted within General Relativity, they usually require matter sectors specifically designed to support the chosen geometry. It is therefore of interest to explore whether such geometries can be supported entirely by the gravitational sector in modified theories of gravity. In this work, we construct mixed scalar-$f(R)$ theories for which some prescribed regular black-hole geometries are exact vacuum solutions. We analyse under which conditions the reconstruction can be carried out for the Hayward and Simpson-Visser geometries. It is found that for certain choices of the scalar potential, these reconstructions can be carried out satisfactorily for these metrics.

\end{abstract}

\maketitle

\raggedbottom
\enlargethispage{2\baselineskip}

\section{Introduction}\label{sec:introduction}
General relativity (GR) is one of the most elegant and successful physical theories ever proposed. It describes gravitation in
terms of the differential geometry of curved
spacetime, leading to precise predictions that have received remarkable
experimental confirmation \cite{Pound_Rebka_1960_aparent_weight_photons,bertotti_2003_test_GR,Everitt_2011_gravity_prove_B_test_GR,Abbott_2016_GW_binary_BH_merger,akiyama_2019_first_EHT_shadow,gravity_2020_detection,Kramer_2021_strong_field_gravity_tests,event_2022_first,abbott_2025_tests}. However, several shortcomings of Einstein’s theory suggest that it may not be the final description of gravity \cite{Faraoni_beyond_einstein_gravity,Bambi_book}. One of the oldest unresolved theoretical problems of GR is the appearance of singularities in physically relevant solutions of the Einstein field equations. At a spacetime singularity, the classical description breaks down and the predictive power of the formalism is lost. It is widely expected that this problem can be resolved within a theory of quantum gravity \cite{Hedrich_QG_motivations,Bojowald_Singularities_QG,Husain_singularity_resolution_in_QG}. Since we do not yet have a robust theory of quantum gravity, it is useful to investigate phenomenological scenarios in which the singularities predicted by GR are avoided. Regular black holes (RBHs) provide a representative example of this line of research.

Within classical gravitational theories, RBHs can be obtained in GR by introducing suitable matter sources, including nonlinear electromagnetic fields \cite{Ayon-Beato-1998,Ayon-Beato-1999,Ayon-Beato-2000,Bronnikov_2001,Dymnikova_2004,Ayon-Beato-2005,BALART_2014,Fan_Wang_2016,Bronnikov_2018,Li_Lu_2023,BOKULIC_2024,Bokulic_2026}, scalar fields, either alone \cite{Bronnikov_Fabris_2006, Karakasis_2023_regular_compact_objects_scalar_hair,Pereira_2024_k_essence_theories,Parvez_2026_RBH_phantom_DBI_field} or combined with other matter sectors \cite{Bronnikov_Walia_2022_Field_sources_SV_spacetimes,Pedro_Cañate_2022_RBH_phantom_field_NED_,Rodrigues_Silva_2023_phantom_field_NED,Li_Lu_2024_RBH_Einstein_Maxwell_scalar_gravity,Pereira_2025_RBH_noncanonical_scalar_NED,Cordeiro_2026_scalar_scalar_coupled_electrodynamics,lobo_2026_black_bounce_solutions_self_interacting}, and effective anisotropic fluids \cite{Dymnikova-1992,Dymnikova_2002_Cosmological_term_source_mass,Mbonye_Kazanas_2005_RBH_end_product_gravitational_collapse,Hayward:2005_original_paper,santos_2024_RBH_Kiseleve_anisotropic_fluid,Firouzjahi_2026_RBH_anisotropic_source_Hydrodynamic_EoS}. Alternatively, RBHs have also been investigated within modified theories of gravity, including curvature-based theories in the metric approach, such as $f(R)$, $f(\mathcal{G})$ and higher-curvature gravities \cite{rodrigues_2016_generalisation_RBH_fR,de_Silva_2018_RBH_fG_gravity,Bueno_RBH_pure_gravity,Bueno_RBH_4D}, curvature-based modifications formulated within the Palatini approach~\cite{olmo_2014_geonic_BH,Bambi_wormholes_nonsingular_spacetimes_Platini,Olmo_Palatini_2022}, and torsion- and nonmetricity-based extensions \cite{junior_2015_RBH_fT,Junior_2023_RBH_fQ,junior_2024_RBH_fQBQ}, among others. Scalar-tensor theories have also been explored as a framework for constructing RBHs \cite{babichev_2020_RBH_dhost_theories,baake_2021_RBH_dhost_theories,bronnikov_2023_arbitrary_scalar_tensor}.

Given the difficulty of obtaining RBHs directly as solutions of the field equations of a given gravitational theory, many regular geometries, such as the Hayward \cite{Hayward:2005_original_paper} and Simpson-Visser \cite{Simpson--Visser_original_paper_2018} geometries, were originally introduced at the metric level as modifications of known black-hole solutions, in which the singular interior is replaced by a regular core. 

It is worth noting, however, that RBHs have also been obtained directly as exact vacuum solutions of modified gravitational theories \cite{Bueno_RBH_pure_gravity}. Alternatively, reconstruction methods have been employed to build modified gravitational theories admitting prescribed regular geometries as vacuum solutions. Examples include scalar-tensor gravity for the Simpson-Visser geometry \cite{bronnikov_2023_arbitrary_scalar_tensor}, extended mimetic gravity for the Hayward geometry \cite{Giesel_2025_geometry_first_mimetic_gravity}, and pure-gravity approaches for black-bounce geometries \cite{mazza_2026_gravity_firsr_blackbouncestraversablewormholes}, among others.

In this work, we follow the approach proposed in Ref.~\cite{suvorov2021inverse}, in which the gravitational sector is enlarged within the framework of mixed scalar-$f(R)$ gravity to construct theories that admit a prescribed regular metric as an
exact vacuum solution. We apply this procedure to the Hayward and Simpson-Visser geometries, analysing the conditions under which the reconstruction can be carried out and showing how a suitable nontrivial potential allows us to obtain real and well-behaved scalar profiles, both in the exterior regions and across the horizons.

The work is organized as follows. In Sec.~\ref{sec:gravity-framework}, we introduce the family of mixed scalar-$f(R)$ theories upon which the reconstruction method is based. In Sec.~\ref{sec:inverse-method}, we present the reconstruction method in mixed scalar-$f(R)$ gravity. In Sec.~\ref{sec:recontruction-regular-geometries}, we apply the method to the Hayward and Simpson-Visser geometries. Finally, in Sec.~\ref{sec:conclusions}, we summarize the main results and discuss possible extensions of the work.


\section{Mixed scalar-{\boldmath $f(R)$} gravity}\label{sec:gravity-framework}
To implement the construction of Ref.~\cite{suvorov2021inverse}, we consider mixed scalar-$f(R)$ gravity, which combines scalar-tensor ingredients with an $f(R)$-type structure. The theory considered in Ref.~\cite{suvorov2021inverse} is a particular case of a general class of theories studied in Refs.~\cite{Hwang:2002,Hwang:2005}. The total action is
\begin{equation}
\begin{aligned}
    S &= \kappa\int d^4x\sqrt{-g}\,f(X)+S_{\mathrm M},
    \qquad \kappa=(16\pi G)^{-1},\\
    X &\equiv F(\phi)R+V(\phi)
    -\omega(\phi)\nabla_\alpha\phi\nabla^\alpha\phi.
\end{aligned}
\label{eq:total-action}
\end{equation}
We work in units in which $c=1$. Here, $S_{\text{M}}$ denotes the matter action, $R$ is the Ricci scalar associated with the spacetime metric $g_{\mu\nu}$, $\phi$ is the scalar field, and $F$, $V$ and $\omega$ are arbitrary functions. The function $f$ introduces an arbitrary dependence on the scalar quantity $X$. Within $X$, $F$ controls the non-minimal scalar-curvature coupling, $V$ plays the role of a scalar potential and $\omega$ determines the kinetic coupling of the scalar field.

In this work, we focus on vacuum solutions of this theory. Therefore, we set $S_{\text{M}}=0$, so the total action reduces to its gravitational part,
\begin{equation}
    S=\kappa\int d^4x\sqrt{-g}\,f(X).
    \label{eq:vacuum-action}
\end{equation}

Varying the action with respect to the metric gives the modified gravitational field equations, which are the analogue of the Einstein equations in this theory:
\begin{equation}\label{eq: metric-equation}
\begin{split}
    & F(\phi)f'(X)R_{\mu\nu}-\frac{f(X)}{2}g_{\mu\nu}+g_{\mu\nu}\Box\left[F(\phi)f'(X)\right] \\
    &-\nabla_\mu \nabla_\nu\left[F(\phi)f'(X)\right]-\omega(\phi)f'(X)\nabla_\mu\phi\nabla_\nu\phi=0,
\end{split}
\end{equation}
where $f'(X)\equiv df/dX$, and $\Box\equiv \nabla_\alpha \nabla^\alpha$ is the covariant d'Alembertian associated with the metric $g_{\mu\nu}$.

Then, varying the action with respect to $\phi$ gives the scalar field equation:
\begin{equation}\label{eq: scalar-field-equation}
\begin{split}
    & f'(X)\left[2\omega(\phi)\Box\phi+\frac{d\omega(\phi)}{d\phi}\nabla_\alpha\phi \nabla^\alpha \phi \right.\\
    & \left.+R\frac{dF(\phi)}{d\phi}+\frac{dV(\phi)}{d\phi}\right]+2\omega(\phi)\nabla^\alpha \phi \nabla_\alpha f'(X)=0.
\end{split}
\end{equation}
Equations \eqref{eq: metric-equation} and \eqref{eq: scalar-field-equation} provide the starting point for the reconstruction procedure described in the next section.


\section{The reconstruction method}\label{sec:inverse-method}
To construct a mixed scalar-$f(R)$ theory that admits a prescribed metric as an exact vacuum solution, we follow the reconstruction method of Ref.~\cite{suvorov2021inverse}, which is based on two sufficient conditions.

The first condition is to require the scalar quantity $X$ to be constant, i.e., 
\begin{equation}\label{eq:general-kinematic-constraint}
    X=F(\phi)R+V(\phi)-\omega(\phi)\nabla_\alpha \phi \nabla^\alpha \phi =X_0,
\end{equation}
where $X_0$ is a constant. This is the kinematic constraint equation. Since $X$ is a scalar, the condition $X=X_0$ is independent of the coordinate system, even if its explicit expression may look different in another chart.

Once we choose the seed metric, the condition in Eq.~\eqref{eq:general-kinematic-constraint} becomes a constraint equation for the scalar field $\phi$, after specifying the functions $F, V$ and $\omega$.

The second condition is to choose the function $f$ so that $X_0$ is both a zero and a critical point of the function, which means
\begin{equation}\label{eq: zero-and-critical-point-condition}
    f(X_0)=0,\quad f'(X_0)=0.
\end{equation}

If the conditions in Eq.~\eqref{eq: zero-and-critical-point-condition} are satisfied, and if we can find a scalar field $\phi$ that solves the kinematic constraint in Eq.~\eqref{eq:general-kinematic-constraint}, then the given metric satisfies the field gravitational and scalar-field equations for the action introduced in Sec.~\ref{sec:gravity-framework}.

These conditions are sufficient but not necessary. That is to say, if these conditions are satisfied, then the seed metric is guaranteed to be an exact vacuum solution of the reconstructed theory. However, the converse does not necessarily hold. A metric could still solve the field equations even if one of these conditions, or even both, were not satisfied.

\section{Reconstruction of regular geometries}\label{sec:recontruction-regular-geometries}
In this section we apply the reconstruction method described in Sec.~\ref{sec:inverse-method} to the regular geometries introduced by Hayward~\cite{Hayward:2005_original_paper} and Simpson-Visser~\cite{Simpson--Visser_original_paper_2018}. In Schwarzschild-like coordinates, both metrics can be written in the form
\begin{equation}\label{eq:general-metrics}
    ds^2=-A(r)dt^2+\frac{dr^2}{A(r)}+B(r)d\Omega^2.
\end{equation}
For the Hayward geometry, the metric functions are
\begin{equation}
    \begin{aligned}
        A(r) &= F_H(r), \qquad B(r)=r^2,\\
        F_H(r) &= 1-\frac{2mr^2}{r^3+2\ell^2 m}.
    \end{aligned}
\end{equation}
For the Simpson-Visser geometry:
\begin{equation}
    \begin{aligned}
        A(r) &= F_{SV}(r), \qquad B(r)=r^2+a^2,\\
        F_{SV}(r) &= 1-\frac{2m}{\sqrt{r^2+a^2}}.
    \end{aligned}
\end{equation}
Here, the subscripts $H$ and $SV$ refer to the Hayward and Simpson-Visser geometries, respectively. Moreover, $m>0$ denotes the gravitational mass, while $\ell>0$ and $a>0$ are the corresponding regularization parameters.

Both geometries are spherically symmetric, and asymptotically flat, with static exterior regions, but differ in their regularization mechanisms. In the Hayward geometry, the central region approaches a de Sitter core with an effective cosmological constant $\Lambda=3/\ell^2$. By contrast, in the Simpson-Visser geometry, the Schwarzschild singularity is replaced by a regular hypersurface, where the areal radius $R(r)=\sqrt{r^2+a^2}$ reaches its minimum value $R(0)=a$.

The horizon structure depends on the parameter of each geometry. For Hayward, three regimes arise: a non-extremal regular black hole with two horizons ($m>m_*$), an extremal regular black hole with a degenerate horizon ($m=m_*$), and a horizonless regular configuration $(m < m_*)$, where $m_* = \frac{3\sqrt{3}}{4}\ell$. For Simpson-Visser,  the range $0<a<2m$ describes a regular black-bounce regime with two horizons located at $r_\pm =\pm \sqrt{4m^2-a^2}$. At $a=2m$, the geometry describes a one-way wormhole with an extremal null throat at $r=0$, whereas $a>2m$ corresponds to a two-way traversable wormhole.

We consider all three Hayward regimes and restrict the Simpson-Visser analysis to the black-bounce regime. Furthermore, while $r$ is the areal radius in the Hayward geometry, the Simpson-Visser radial coordinate extends over the entire real line. We focus on the positive-$r$ branch, denoting the corresponding horizon by $r_h=r_+$.

Since the Schwarzschild-like coordinates become singular at the horizons, we distinguish between reconstructions performed in the exterior and those extended across the horizons using regular coordinates. 

We begin by restricting our analysis to the
exterior region of the black-hole geometries and the positive radial domain of the horizonless Hayward configuration. For the reconstruction, we adopt the following functional choices considered in Ref.~\cite{suvorov2021inverse}:
\begin{equation}
    \begin{aligned}
        &f(X)=X^{1+\delta},\quad \delta>0
        \Rightarrow X_0=0,\\
        &F(\phi)=\phi,\quad
        \omega(\phi)=\phi^{-1}.
    \end{aligned}
    \label{eq:suvorov-choices}
\end{equation}
The choice of the function $f$ represents a potentially infinitesimal deviation from standard scalar-tensor gravity and generalizes the $f(R)=R^{1+\delta}$ theories~\cite{suvorov2021rezzolla}, while the choices for the functions $F$ and $\omega$ are inspired by Brans-Dicke theory~\cite{Brans_Dicke_paper_1961}. The scalar potential $V(\phi)$ is left unspecified at this stage.

Furthermore, some assumptions about the scalar field are needed to obtain the desired physical properties. Since both geometries are static and spherically symmetric, we consider a radial scalar field, i.e., $\phi=\phi(r)$. Thus,
\begin{equation}\label{eq:kinetic term}
    \nabla_\alpha\phi\nabla^\alpha\phi
    =A(r)\left(\frac{d\phi}{dr}\right)^2.
\end{equation}
Following Ref.~\cite{suvorov2021inverse}, we impose the asymptotic condition $\phi(r)\rightarrow 1$ as $r\rightarrow \infty$, so that the non-minimal coupling $F(\phi)R$ approaches the standard curvature term $R$ at large radii. Since we are making Brans-Dicke-inspired choices, we also impose $\phi>0$~\cite{Santiago_On_the_energy_momentum_tensor_scalar_tensor_theories_1999}. We expect the scalar field to exhibit larger deviations from its asymptotic value near the compact object, while approaching $\phi=1$ at large radii. We therefore consider scalar profiles that approach unity from above and decrease with radius, selecting the negative branch, $d\phi/dr<0$. 

For the simplest case of a vanishing scalar potential, $V(\phi)=0$, the kinematic constraint does not admit real, nonvanishing scalar-field profiles throughout the regions under consideration for either geometry. Therefore, this choice for the potential, together with the remaining functional choices considered here, is too restrictive for both geometries. This limitation motivates the introduction of a nontrivial scalar potential.

The role of the potential is to provide additional functional freedom in the kinematic constraint. In practice, we use this freedom not to determine the most general scalar potential, but to choose a suitable one so that the radicand appearing in the scalar-field equation becomes non-negative. This allows us to obtain real scalar profiles in the region of interest.

With these choices, the kinematic constraint $X=X_0$ becomes
\begin{equation}\label{eq:kinematic-constraint}
    \phi R+V(\phi)-\phi^{-1}\nabla_\alpha\phi\nabla^\alpha\phi =0.
\end{equation}

Given that the Ricci scalars for the metrics under consideration are given by
\begin{equation}
\begin{aligned}
    R_H(r)&=
    \frac{24\ell^2m^2(4\ell^2m-r^3)}
    {(r^3+2\ell^2m)^3},\\
    R_{SV}(r)&=
    \frac{2a^2(3m-\sqrt{r^2+a^2})}
    {(r^2+a^2)^{5/2}}.
\end{aligned}
\label{eq:ricci-scalars}
\end{equation}
and that, under the assumptions made for the scalar field, $\nabla_\alpha \phi \nabla^\alpha \phi$ is given by Eq.~\eqref{eq:kinetic term}, the kinematic constraint~\eqref{eq:kinematic-constraint} leads to the following first-order equation, valid for both geometries:
\begin{equation}
    \frac{d\phi}{dr}
    =-\sqrt{\frac{N_i(r)}{D_i(r)}},
    \qquad i=H,SV,
    \label{eq:general-nonzero-V}
\end{equation}

For the Hayward geometry, the numerator and denominator are given by

\begin{equation}
\begin{aligned}
N_H(r)&\equiv\phi(r)\Big[
24\ell^2m^2\phi(r)(4\ell^2m-r^3)\\
&\qquad+V(\phi(r))S_H^3(r)\Big],\\
D_H(r)&\equiv S_H^2(r)P_H(r),
\end{aligned}
\label{eq:hayward-nonzero-V-functions}
\end{equation}

where
\begin{equation}
\begin{aligned}
S_H(r)&\equiv r^3+2\ell^2m,\\
P_H(r)&\equiv r^3-2mr^2+2\ell^2m.
\end{aligned}
\end{equation}

Similarly, for the Simpson-Visser geometry, 
\begin{equation}
\begin{aligned}
N_{SV}(r)&\equiv \phi(r)\Big[
V(\phi(r))T_{SV}^{5/2}(r)\\
&\quad+2a^2\phi(r)
\big(3m-\sqrt{r^2+a^2}\big)\Big],\\
D_{SV}(r)&\equiv T_{SV}^2(r)P_{SV}(r),
\end{aligned}
\label{eq:SV-nonzero-V-functions}
\end{equation}
where
\begin{equation}
\begin{aligned}
T_{SV}(r)&\equiv r^2+a^2,\\
P_{SV}(r)&\equiv \sqrt{r^2+a^2}-2m.
\end{aligned}
\end{equation}

Both equations are the starting point for the exterior and horizon-crossing reconstructions. As discussed earlier, the condition $X=X_0$ is independent of the coordinate system. In the present case, the constraint retains the same explicit form in Schwarzschild-like coordinates and Eddington-Finkelstein coordinates. This follows because the transformation leaves the radial coordinate unchanged and, for the ansatz $\phi=\phi(r)$, the quantity $\nabla_\alpha\phi\nabla^\alpha\phi
    =A(r)\left(d\phi/dr\right)^2$ has the same expression in both coordinate systems. What changes between the two analyses is the radial domain we wish to cover and, consequently, the choice of the scalar potential.

\subsection{Exterior reconstructions}
We now apply the reconstruction procedure to the exterior regions. In these domains, $P_i(r)>0$, $S_H(r)>0$ and $T_{SV}(r)>0$, so the sign of the radicand is controlled by the numerators $N_i(r)$. A direct and minimal way to make the radicands positive is to choose its numerator as positive constants, 
\begin{equation}
    N_H(r)=C_1>0,\qquad
    N_{SV}(r)=C_2>0.
    \label{eq:exterior-constant-numerators}
\end{equation}
Solving these conditions for the potential, we obtain, for the Hayward geometry,
\begin{equation}\label{eq:hayward-potential-C1}
     V_H(\phi(r))
    =
    \frac{
    C_1
    +
    24\ell^2m^2\left(r^3-4\ell^2m\right)\phi^2(r)
    }
    {\left(r^3+2\ell^2m\right)^3\phi(r)}.
\end{equation}
and for the Simpson-Visser geometry,
\begin{equation}\label{eq:simpson-potential-C2}
     V_{SV}(\phi(r))
    =
    \frac{
    C_2
    +
    2a^2\left(\sqrt{r^2+a^2}-3m\right) \phi^2(r)
    }
    {\left(r^2+a^2\right)^{5/2}\phi(r)}.
\end{equation}
Once these potentials are imposed, the differential equations take the simplified form
\begin{equation}
    \frac{d\phi}{dr}
    =-\sqrt{\frac{C_i}{D_i(r)}},
    \qquad i=H,SV,
    \label{eq:exterior-reconstructions-ode}
\end{equation}
where $C_H\equiv C_1$ and $C_{SV}\equiv C_2$.

At large radii, the derivatives behave as 
\begin{equation}
\begin{aligned}
    \phi_H'(r)&\sim-\sqrt{C_1}\,r^{-9/2},\\
    \phi_{SV}'(r)&\sim-\sqrt{C_2}\,r^{-5/2}.
\end{aligned}
\label{eq:exterior-asymptotics}
\end{equation}
These behaviours are compatible with the asymptotic condition $\phi(r)\rightarrow 1$ as $r\rightarrow \infty$, since the derivatives decay sufficiently rapidly for the scalar fields to approach finite limits.

\begin{figure}[!htbp]
    \centering

    \subfloat[Radial scalar profile, $\phi(r)$.]{%
        \includegraphics[width=0.85\columnwidth]
        {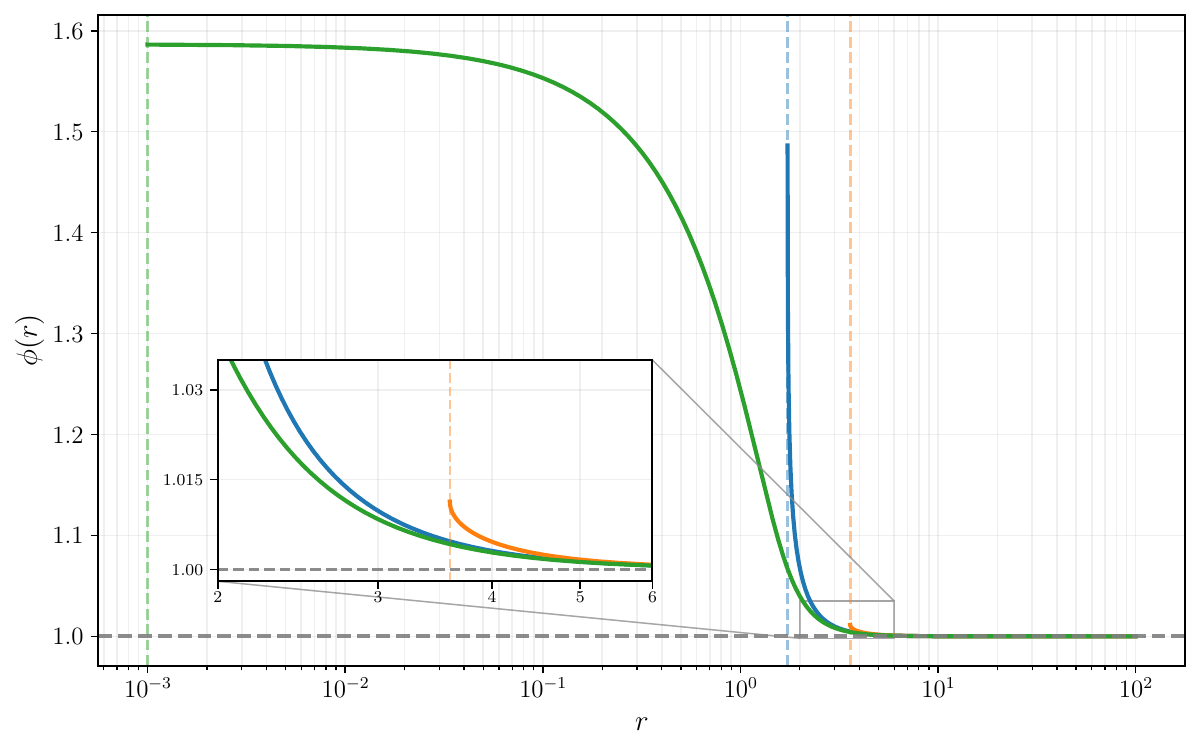}%
    }

    \par\vspace{0.3em}

    \subfloat[$V(\phi(r))$ for the black-hole regimes.]{%
        \includegraphics[width=0.85\columnwidth]
        {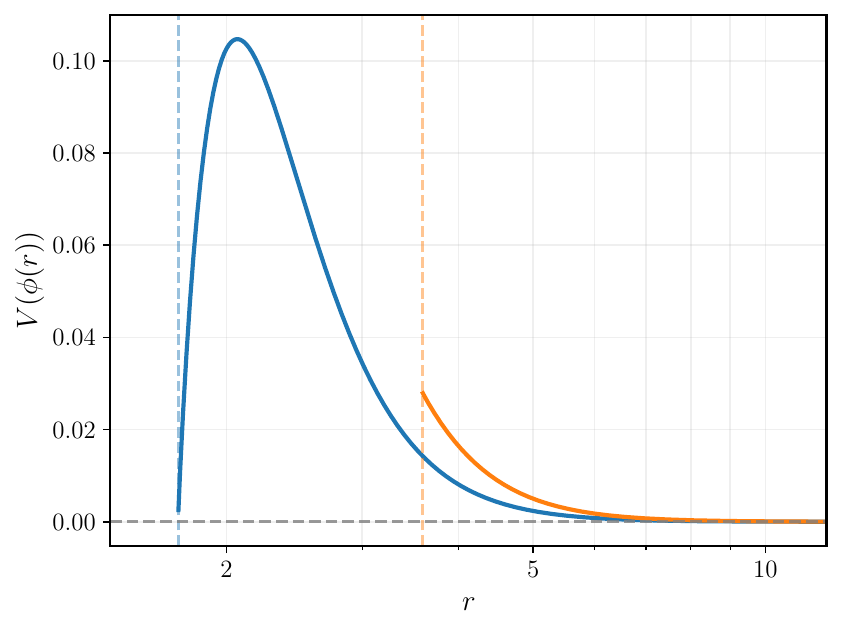}%
    }

    \par\vspace{0.3em}

    \subfloat[$V(\phi(r))$ for the horizonless regime.]{%
        \includegraphics[width=0.85\columnwidth]
        {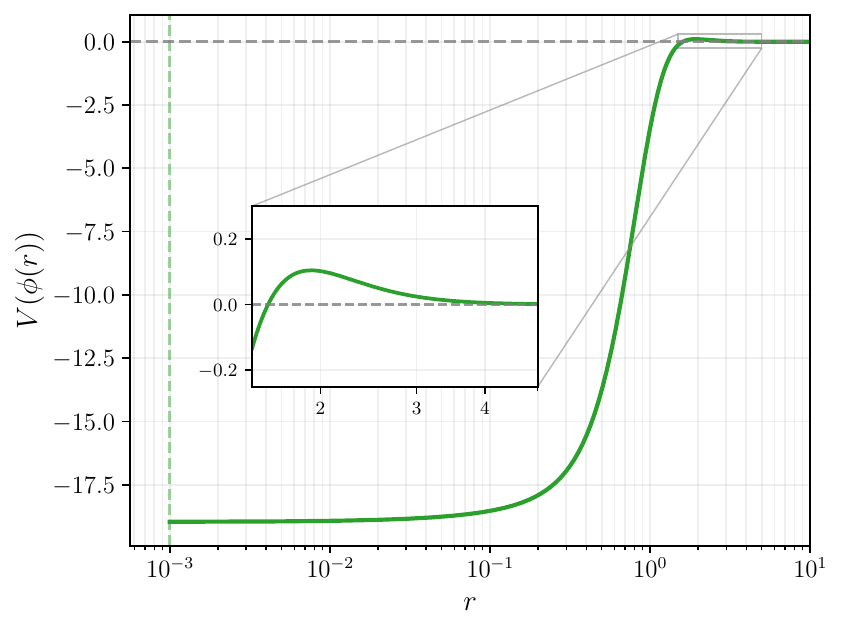}%
    }

    \caption{Exterior reconstruction for the Hayward geometry with $N_H(r)=C_1$. Panel (a) shows the radial scalar profile, while panels (b) and (c) show the reconstructed potential $V(\phi(r))$
    for the different regimes. The horizontal dashed lines indicate $\phi=1$ in panel (a) and $V=0$ in panels (b) and (c). Vertical dashed lines mark the corresponding horizons in the black-hole
    configurations. The insets highlight regions that are difficult to distinguish in the main plots. Blue, orange, and green curves correspond to the extremal, non-extremal, and horizonless regimes, respectively. We set $\ell=1$, $C_1=1$,
    and $m/m_*=1$, $1.5$, and $0.8$ for the three regimes, respectively.}
    \label{fig:hayward-exterior-NH-C1}
\end{figure}

\begin{figure*}[t]
    \centering

    \subfloat[Radial scalar profile, $\phi(r)$.%
    \label{subfig:Simpson-exterior-phi}]{%
        \includegraphics[width=0.45\textwidth]
        {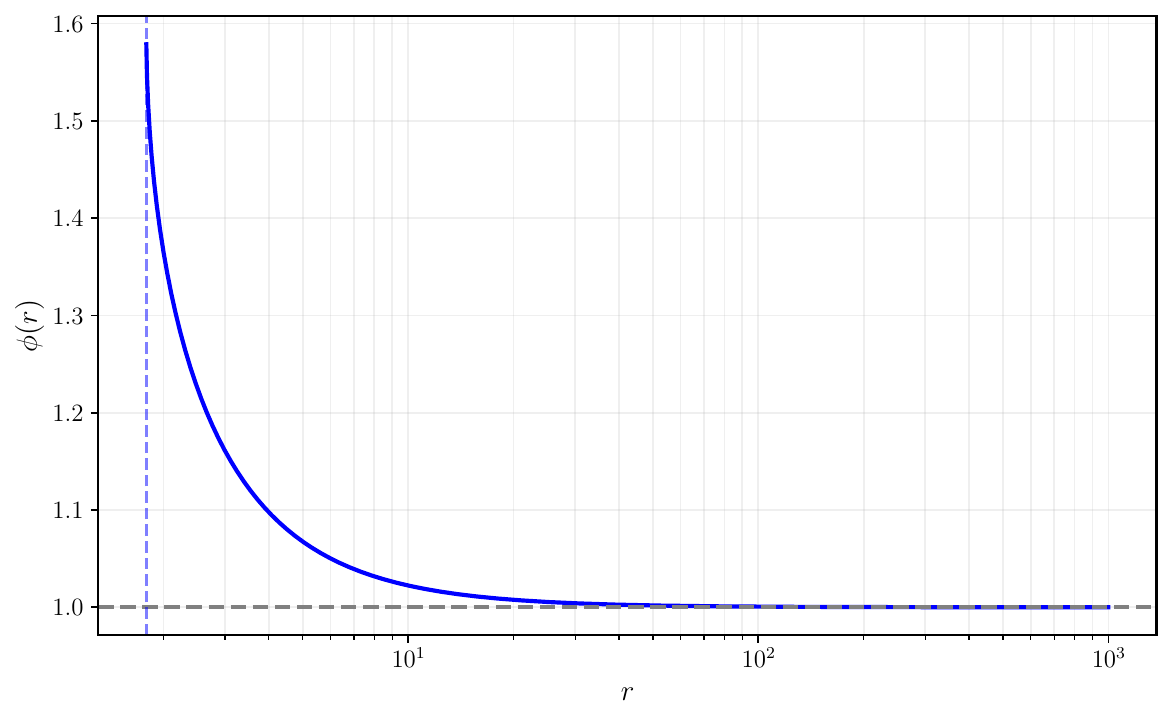}%
    }
    \hfill
    \subfloat[Potential along the radial solution,
    $V(\phi(r))$.%
    \label{subfig:Simpson-exterior-Vradial}]{%
        \includegraphics[width=0.45\textwidth]
        {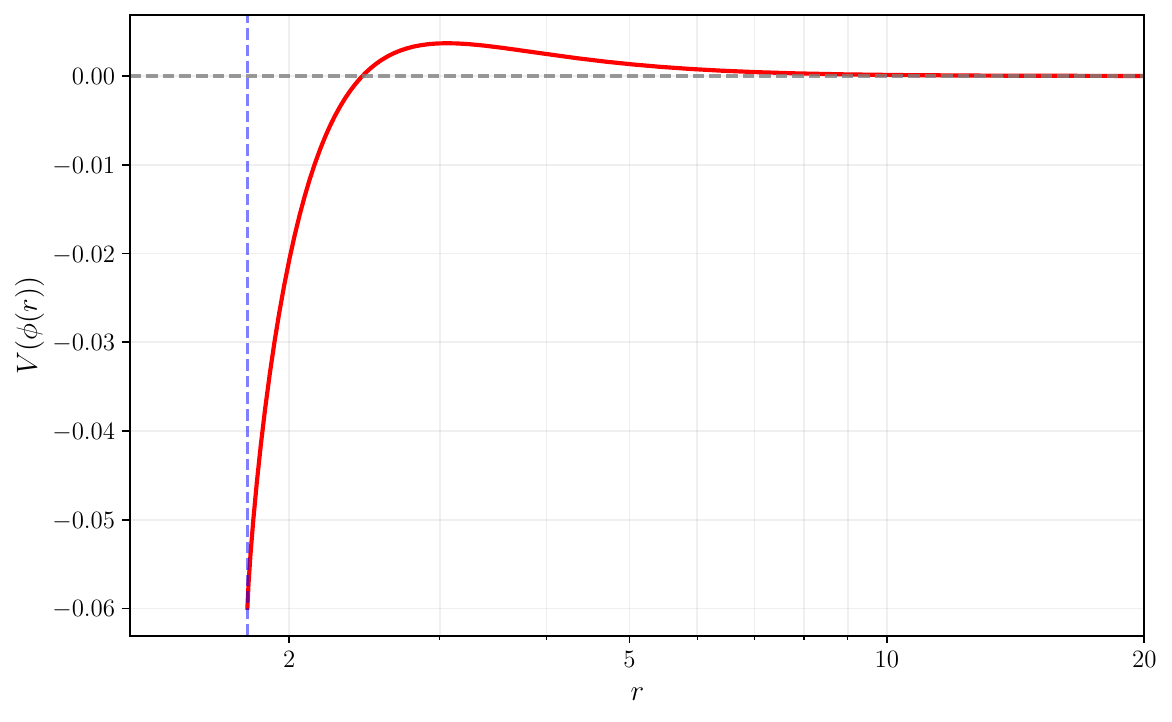}%
    }

    \caption{Exterior reconstruction for the
    Simpson-Visser geometry in the regular
    black-bounce regime $0<a<2m$, with
    $N_{SV}(r)=C_2$. Panels (a) and (b) show
    the radial scalar profile $\phi(r)$ and
    the reconstructed potential $V(\phi(r))$,
    respectively. The horizontal dashed line
    in panel (a) indicates the asymptotic
    value $\phi=1$, while the vertical dashed
    line marks the horizon $r_h$. In panel (b),
    the horizontal dashed line denotes $V=0$.
    We set $m=1$, $a=0.9$, and $C_2=1$.}
    \label{fig:Simpson-exterior-NSV-C2}
\end{figure*}

With this boundary condition, we solve the differential equations numerically and substitute the resulting $\phi(r)$ into the corresponding expressions for the scalar potentials. The results are shown in Figs.~\ref{fig:hayward-exterior-NH-C1} and~\ref{fig:Simpson-exterior-NSV-C2}.

In both figures, we can confirm that the exterior reconstructions yield real scalar profiles throughout the integration domains. 

For the Hayward geometry, the scalar field is real and smooth in all three domains considered. It decreases monotonically and approaches $\phi=1$ as $r\rightarrow \infty$. In the black-holes cases, the profiles are defined only outside the outer horizon, whereas the horizonless profile starts from a finite inner integration radius. The latter is qualitatively similar to the nodeless scalar profiles appearing in ground-state boson-star configurations~\cite{liebling2023dynamical}. 

The potential tends to zero at large radii. In the black-hole cases, it remains positive throughout the exterior domain, while in the horizonless case it changes sign before decaying to zero.

For the Simpson-Visser geometry, the scalar field exhibits a similar behaviour outside the horizon. However, the potential starts from a negative value near the horizon, crosses zero, develops a small positive region, and then decays to zero at large radii.

These particular reconstructions are still limited to the exterior regions. Since the denominators $D_i(r)$ retain the horizon factors $P_{i}(r)$, the scalar-field derivatives become singular as the horizons are approached, preventing a smooth horizon-crossing extension. This motivates the next part, where we investigate horizon-crossing reconstructions.

\subsection{Horizon-crossing reconstructions}
In Schwarzschild-like coordinates, the metric in Eq.~\eqref{eq:general-metrics} appears to be singular at the zeros of $A(r)$. This motivates the search for more suitable coordinates, such as Eddington-Finkelstein or Kruskal coordinates, which allow the metric to be extended smoothly across the horizons. 

Since we do not need the full maximal extension, we use advanced Eddington-Finkelstein coordinates. To do so, we introduce the tortoise coordinate through $dr^*=dr/A(r)$ and define the advanced null coordinate $v=t+r^*$. In the coordinates $(v,r,\theta,\varphi)$, the metric becomes:
\begin{equation}\label{eq:hayward-advanced-EF}
ds^2=-A(r)dv^2+2dv\,dr+B(r)d\Omega^2,
\end{equation}
which is regular for $0<r< \infty$, including the horizons. Thus, the original  Schwarzschild-like manifold is contained in a larger Eddington-Finkelstein manifold. 

As discussed above, the change to $(v,r,\theta,\varphi)$ leaves the kinematic constraint unchanged for $\phi=\phi(r)$. Since the extended manifold contains the horizons, the reconstructed scalar-field equation must also be regular there. The denominator of the radicand contains the horizon factors $P_i(r)$, which vanish at the horizons. To remove the corresponding
divergences, we choose the numerator to contain the same factors,
\begin{equation}
    \begin{aligned}
        N_H(r)&=C_3P_H(r),\\
        N_{SV}(r)&=C_4P_{SV}(r),
    \end{aligned}
    \qquad C_3,C_4>0.
    \label{eq:hayward-NH-regularized}
\end{equation}
Solving these conditions for the potential, we obtain, for the Hayward geometry,

\begin{equation}
\begin{aligned}
V_H(\phi(r))
&=\frac{2C_3\ell^2m+C_3r^2(r-2m)}
{(r^3+2\ell^2m)^3\phi(r)}\\
&\quad+
\frac{24\ell^2m^2(r^3-4\ell^2m)\phi(r)}
{(r^3+2\ell^2m)^3}.
\end{aligned}
\label{eq:hayward-potential-regularized}
\end{equation}

and for the Simpson-Visser geometry,

\begin{equation}
\begin{aligned}
V_{SV}(\phi(r))
&=\frac{C_4(\sqrt{r^2+a^2}-2m)}
{(r^2+a^2)^{5/2}\phi(r)}\\
&\quad+
\frac{2a^2(\sqrt{r^2+a^2}-3m)\phi(r)}
{(r^2+a^2)^{5/2}}.
\end{aligned}
\label{eq:simpson-potential-regularized}
\end{equation}

Once these choices are imposed, the differential equations take the simplified form
\begin{equation}
\begin{aligned}
    \phi_H'(r)&=-\frac{\sqrt{C_3}}{S_H(r)},\\
    \phi_{SV}'(r)&=-\frac{\sqrt{C_4}}{T_{SV}(r)}.
\end{aligned}
\label{eq:ode-regularized}
\end{equation}
The horizon factors $P_i(r)$ have disappeared from the denominators, removing the divergences found in the exterior reconstructions. Moreover, at large radii, the derivatives behave as
\begin{equation}
\begin{aligned}
    \phi_H'(r)&\sim-\sqrt{C_3}r^{-3},\\
    \phi_{SV}'(r)&\sim-\sqrt{C_4}r^{-2},
\end{aligned}
\label{eq:horizon-crossing-asymptotics}
\end{equation}
Thus, both reconstructions remain compatible with the asymptotic condition $\phi(r)\rightarrow 1$ as $r\rightarrow \infty$.

\begin{figure}[t]
    \centering

    \subfloat[Radial scalar profile, $\phi(r)$.%
    \label{subfig:hayward-cruce-phi}]{%
        \includegraphics[width=0.92\columnwidth]
        {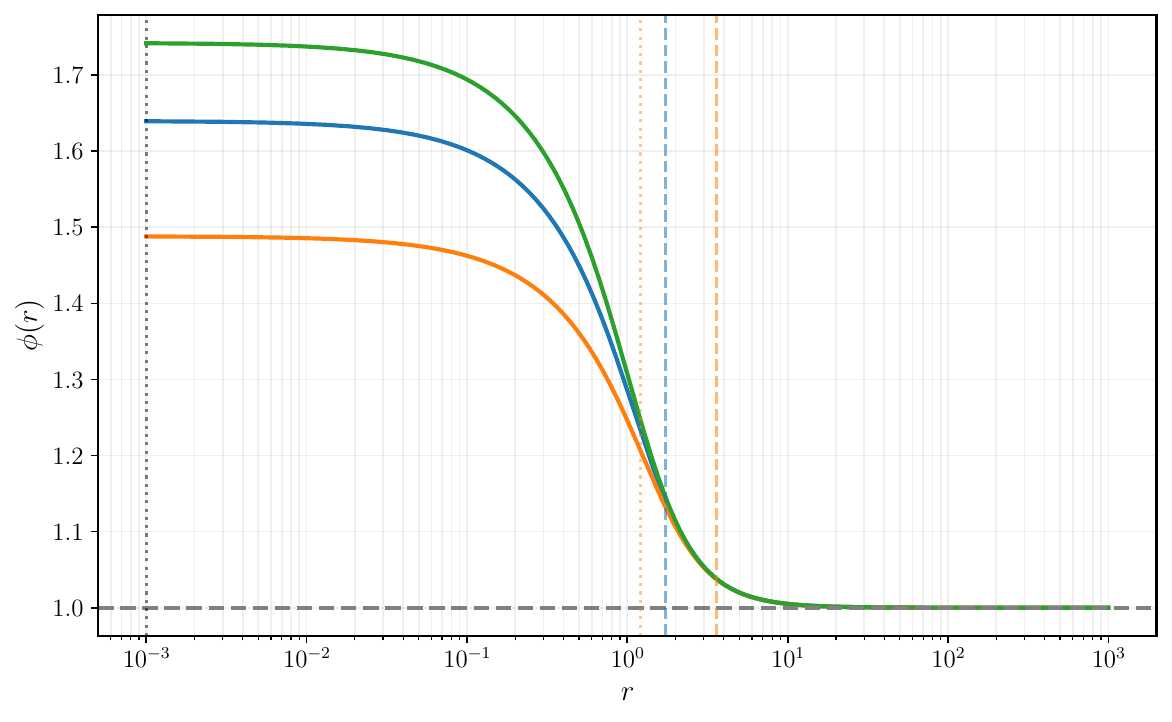}%
    }

    \par\vspace{0.4em}

    \subfloat[Potential along the radial solution,
    $V(\phi(r))$.%
    \label{subfig:hayward-cruce-Vradial}]{%
        \includegraphics[width=0.92\columnwidth]
        {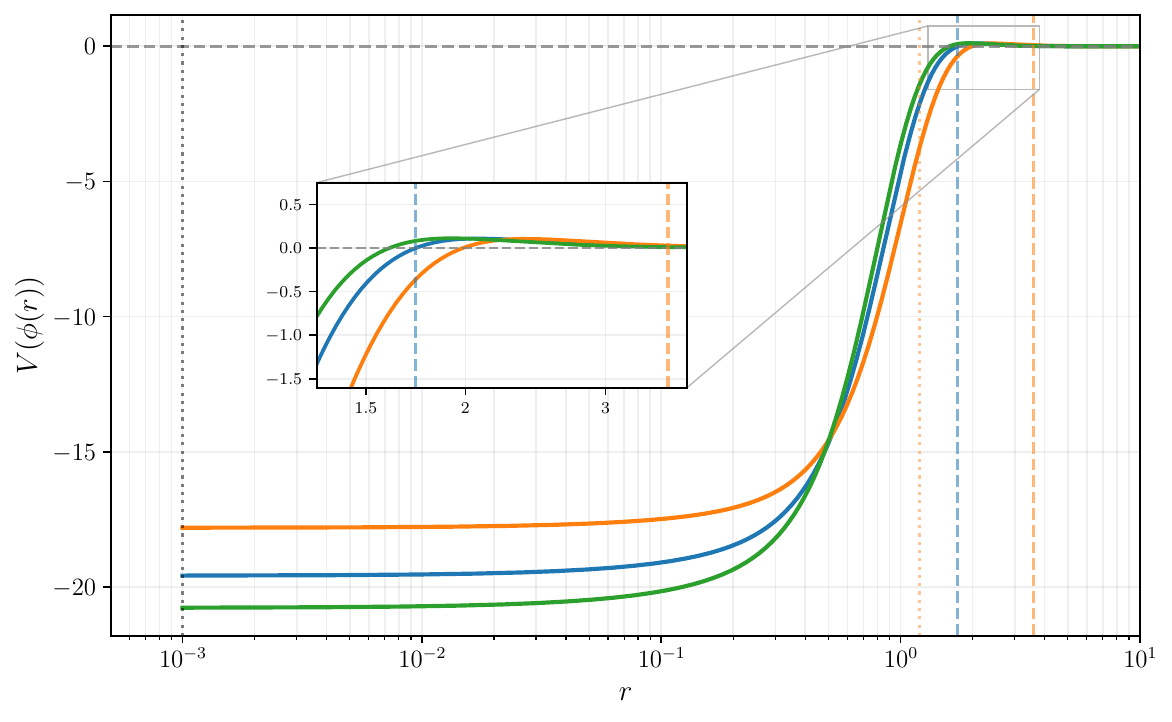}%
    }

    \caption{Horizon-crossing reconstruction for the
    Hayward geometry with $N_H(r)=C_3P_H(r)$.
    Panels (a) and (b) show the radial scalar
    profile $\phi(r)$ and the reconstructed
    potential $V(\phi(r))$, respectively.
    The horizontal dashed lines indicate
    $\phi=1$ in panel (a) and $V=0$ in
    panel (b). Vertical dashed lines mark
    the relevant Hayward horizons and the minimum integration radius $r_{\text{min}}$ (gray).
    The inset highlights details that are
    difficult to distinguish in the main
    plots. Blue, orange, and green curves
    correspond to the extremal, non-extremal,
    and horizonless regimes, respectively.
    We set $\ell=1$, $C_3=1$, and
    $m/m_*=(1,1.5,0.8)$ for the three
    regimes, respectively.}
    \label{fig:hayward-cruce-NH-C3-PH}
\end{figure}

\begin{figure}[t]
    \centering

    \subfloat[Radial scalar profile, $\phi(r)$.%
    \label{subfig:Simpson-cruce-horizontes-phi}]{%
        \includegraphics[width=0.92\columnwidth]
        {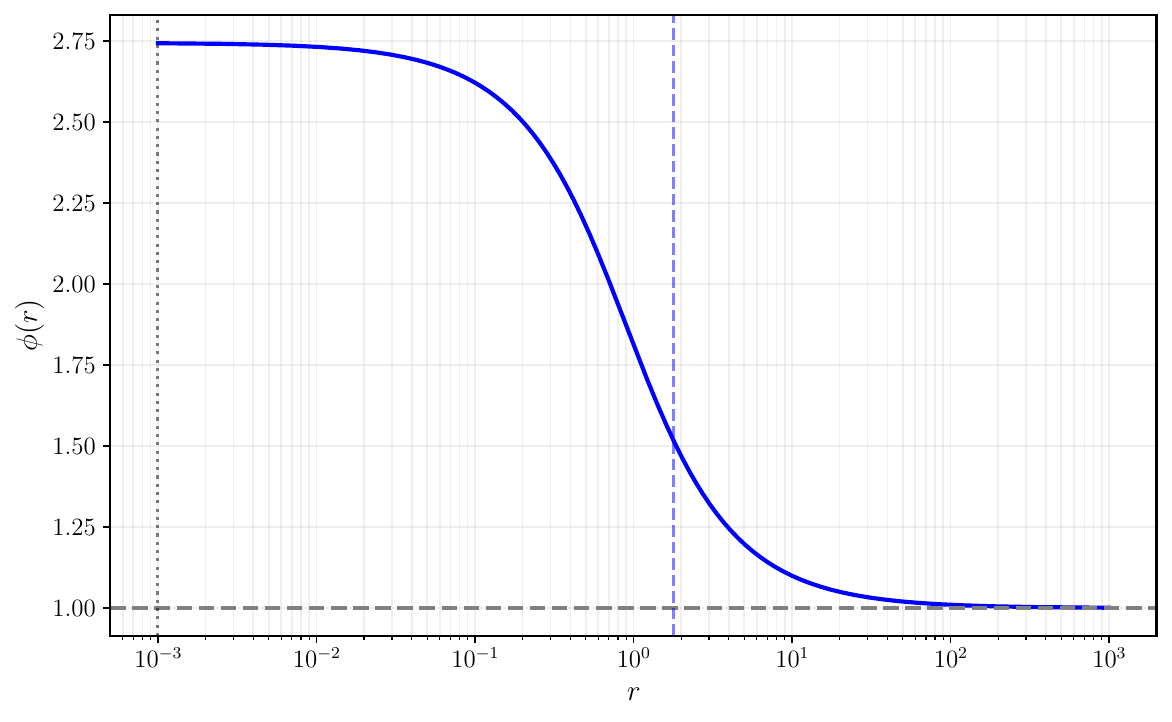}%
    }

    \par\vspace{0.4em}

    \subfloat[Potential along the radial solution,
    $V(\phi(r))$.%
    \label{subfig:Simpson-cruce-horizontes-Vradial}]{%
        \includegraphics[width=0.92\columnwidth]
        {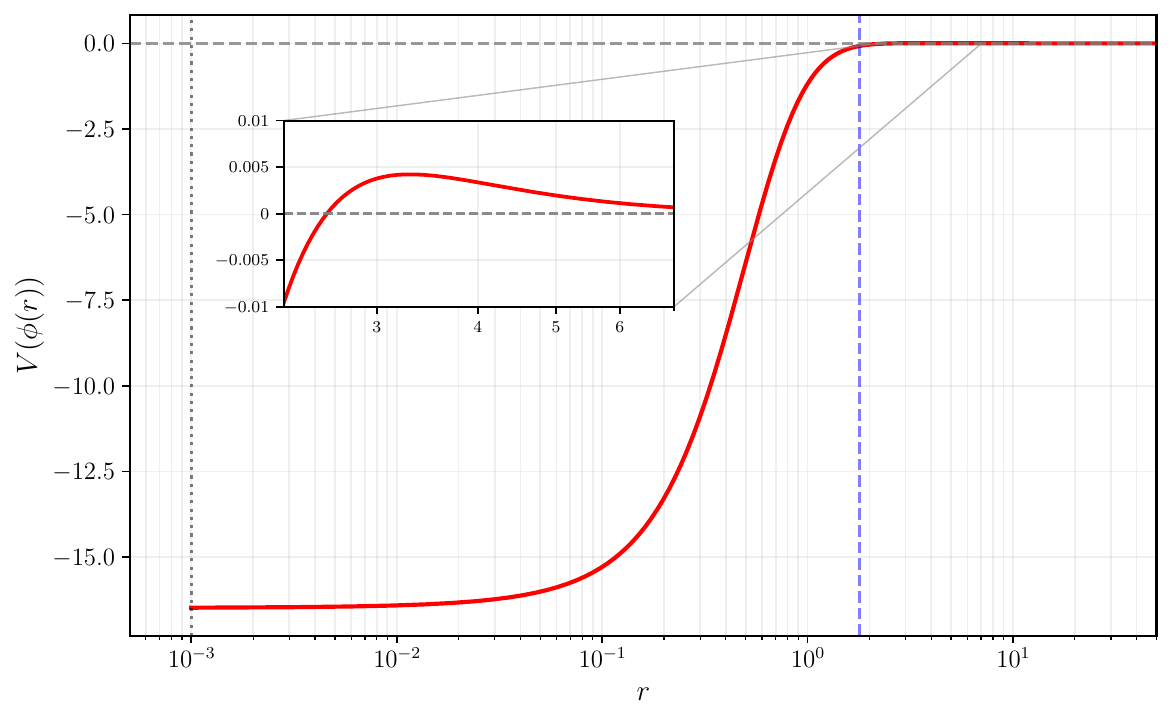}%
    }

    \caption{Horizon-crossing reconstruction for
    the Simpson-Visser geometry in the
    regular black-bounce regime $0<a<2m$,
    with $N_{SV}(r)=C_4P_{SV}(r)$.
    Panels (a) and (b) show the radial
    scalar profile $\phi(r)$ and the
    reconstructed potential $V(\phi(r))$,
    respectively. The horizontal dashed
    line in panel (a) indicates the
    asymptotic value $\phi=1$.
    Vertical dashed lines mark the horizon
    radius $r_h$ (blue) and the minimum
    integration radius $r_{\min}$ (gray).
    In panel (b), the horizontal dashed
    line indicates $V=0$.
    The inset highlights details that are
    difficult to distinguish in the main
    plot. We set $m=1$, $a=0.9$, and
    $C_4=1$.}
    \label{fig:Simpson-cruce-horizontes}
\end{figure}

The numerical results shown in Figs.~\ref{fig:hayward-cruce-NH-C3-PH} and \ref{fig:Simpson-cruce-horizontes} confirm that both horizon-crossing reconstructions yield real and smooth scalar profiles throughout the integration domains, including across the horizons.

For the Hayward geometry, the three scalar profiles exhibit similar behaviour. They start from finite values at the minimum integration radius, $r=r_{\min}$, and decrease monotonically towards the asymptotic value $\phi=1$. For the parameter values considered, the largest deviation from $\phi=1$ occurs in the horizonless case, followed by the extremal and non-extremal cases. Therefore, the horizonless reconstruction requires the largest scalar-field deformation in the inner region. 

The reconstructed potential is also regular across the horizons. It starts from a finite negative value at $r=r_{\min}$, increases, crosses $V=0$, develops a small positive region, and finally decreases towards $V=0$ as $r\rightarrow \infty$. Its absolute value is largest for the horizonless case, followed by the extremal and non-extremal cases. Thus, the potential is mainly negative and localized in the strong-field region, becoming negligible at infinity.

For the Simpson-Visser geometry, we observe similar results. The scalar field remains real and smooth throughout the integration domain, crosses the horizon without divergences, and approaches its asymptotic value. The reconstructed potential is also regular, exhibiting a negative region followed by a small positive region before approaching zero at large radii.

In both cases, the chosen scalar potentials provide regular horizon-crossing reconstructions within the domains considered, allowing the scalar fields to remain real and smooth across the horizons while preserving the expected asymptotic behaviour, $\phi\to 1$ and $V\to 0$.

At this point some comments are in order regarding the relation of our results to previous construction of regular geometries. Within GR, it was shown in Ref.~\cite{Bronnikov_Walia_2022_Field_sources_SV_spacetimes} that, although the Simpson-Visser geometry cannot be sourced by a scalar field or nonlinear electrodynamics taken separately, it can be supported by a combination of a minimally coupled phantom scalar field with a nontrivial potential, together with nonlinear electrodynamics.

In their construction, choosing the negative branch of the scalar field yields a smooth and monotonically decreasing profile that approaches constant values at both asymptotic ends. Our reconstructed scalar field exhibits a qualitatively similar behaviour, remaining regular across the horizons and approaching a constant at infinity. Both scalar potentials vanish asymptotically, although theirs is positive for the uncharged Simpson-Visser geometry, whereas ours changes sign. Furthermore, their scalar field is defined over the entire radial line, while our reconstruction focuses on the positive radial branch, including its extension across the horizon. Finally, in our reconstruction, the scalar field belongs to the modified gravitational sector, and no additional matter sources are required.

A related vacuum reconstruction of the Simpson-Visser geometry was considered in Ref.~\cite{bronnikov_2023_arbitrary_scalar_tensor} within scalar-tensor gravity. Although the scalar field itself remains regular, the corresponding scalar-tensor representation is valid only in separate radial regions, since the nonminimal coupling function vanishes at the areal radius $R=3m$ and diverges at the minimum areal radius $R=a$. In our case, the reconstructed scalar profiles and potentials remain regular throughout the integration domain, including across the horizons, without requiring a similar separation into different radial regions.

Overall, our results complement these previous studies by showing that a suitable nontrivial scalar potential allows the reconstruction of both  the Hayward and Simpson-Visser geometries as vacuum solutions within mixed scalar-$f(R)$ gravity. In particular, the reconstructed scalar profiles remain real and smooth throughout the integration domains, including across the horizons, while satisfying the required asymptotic behaviour.


\section{Conclusions}\label{sec:conclusions}
In this work, we have applied the reconstruction method introduced in Ref.~\cite{suvorov2021inverse} to the Hayward and Simpson-Visser geometries within the framework of mixed scalar-$f(R)$ gravity.

For both geometries, the choice $V(\phi)=0$, together with the functional choices for $f$, $F$, and $\omega$ adopted from Ref.~\cite{suvorov2021inverse}, proved too restrictive, as the kinematic constraint did not admit real, nontrivial scalar-field profiles throughout the regions under consideration. 

We therefore retained these functional choices but introduced a nontrivial scalar potential. For both geometries, the exterior scalar fields were real and smooth within their integration domains, decreasing monotonically towards the asymptotic Newtonian value $\phi_\infty=1$. The reconstructed scalar potentials also exhibited the desired asymptotic behaviour, vanishing at infinity and avoiding a residual contribution in the far-field region. For the Hayward geometry, the potential remained positive in the exterior black-hole configurations, whereas in the horizonless case it changed sign, developing a small positive region before approaching zero asymptotically. A similar behaviour was found for the Simpson-Visser geometry, where the potential also changed sign developing a small positive peak. The horizonless Hayward scalar profile was qualitatively similar to the nodeless scalar profiles appearing in ground-state bosonic-star configurations, although this analogy, as well as the physical interpretation of the reconstructed potential, would require further analysis. 

Once the exterior reconstructions were completed, we extended the scalar fields across the horizons. To do so, we introduced advanced Eddington-Finkelstein coordinates, which remove the coordinate singularities associated with the horizons, and adapted the scalar potentials so that the constraint equations remained regular across these surfaces. With these choices, the scalar profiles crossed the horizons smoothly and without divergences, while preserving the expected asymptotic behaviour, $\phi\rightarrow 1$ and $V\rightarrow 0$.

In conclusion, the main result of this work is that the Hayward and Simpson-Visser regular geometries can be interpreted as exact vacuum solutions of suitable mixed scalar-$f(R)$ theories, within the reconstructed domains, provided that appropriate scalar potentials are introduced. The approach developed here does not generate new regular metrics, but rather provides a modified-gravity interpretation of existing regular metrics originally introduced at the metric level. Its main advantage is that no additional matter sources are required to support these geometries.

Several possible extensions remain open. A natural continuation would be to study gravitational perturbations and the associated quasinormal modes within the reconstructed theories, following the approach proposed in Ref.~\cite{suvorov2021rezzolla}. Other possible directions may be to apply the method to rotating regular metrics, analysing their shadows in connection with astrophysical observations, and exploring whether the horizonless Hayward solution admits a precise bosonic-star-like interpretation within mixed scalar-$f(R)$ gravity.


\begin{acknowledgments}
E.~C. and P.~B. acknowledge financial support from the
Generalitat Valenciana through PROMETEO PROJECT
CIPROM/2022/13. E.~C. is funded by the Beatriz Galindo
Contract No. BG23/00163 (Spain). E.~C. and P.~B. have
been funded by the Ministerio de Ciencia, Innovación y
Universidades, and the Agencia Estatal de Investigación
(Project No. PID2025-171322NB-C21, funded by
MICIU/AEI/10.13039/501100011033).
\end{acknowledgments}


\section*{Data availability}

There are no publicly available research data or software supporting this manuscript. Requests for further information or data should be sent to the authors.


\bibliographystyle{apsrev4-2}
\bibliography{arxiv/references}

\begin{thebibliography}{66}%
\makeatletter
\providecommand \@ifxundefined [1]{%
 \@ifx{#1\undefined}
}%
\providecommand \@ifnum [1]{%
 \ifnum #1\expandafter \@firstoftwo
 \else \expandafter \@secondoftwo
 \fi
}%
\providecommand \@ifx [1]{%
 \ifx #1\expandafter \@firstoftwo
 \else \expandafter \@secondoftwo
 \fi
}%
\providecommand \natexlab [1]{#1}%
\providecommand \enquote  [1]{``#1''}%
\providecommand \bibnamefont  [1]{#1}%
\providecommand \bibfnamefont [1]{#1}%
\providecommand \citenamefont [1]{#1}%
\providecommand \href@noop [0]{\@secondoftwo}%
\providecommand \href [0]{\begingroup \@sanitize@url \@href}%
\providecommand \@href[1]{\@@startlink{#1}\@@href}%
\providecommand \@@href[1]{\endgroup#1\@@endlink}%
\providecommand \@sanitize@url [0]{\catcode `\\12\catcode `\$12\catcode `\&12\catcode `\#12\catcode `\^12\catcode `\_12\catcode `\%12\relax}%
\providecommand \@@startlink[1]{}%
\providecommand \@@endlink[0]{}%
\providecommand \url  [0]{\begingroup\@sanitize@url \@url }%
\providecommand \@url [1]{\endgroup\@href {#1}{\urlprefix }}%
\providecommand \urlprefix  [0]{URL }%
\providecommand \Eprint [0]{\href }%
\providecommand \doibase [0]{https://doi.org/}%
\providecommand \selectlanguage [0]{\@gobble}%
\providecommand \bibinfo  [0]{\@secondoftwo}%
\providecommand \bibfield  [0]{\@secondoftwo}%
\providecommand \translation [1]{[#1]}%
\providecommand \BibitemOpen [0]{}%
\providecommand \bibitemStop [0]{}%
\providecommand \bibitemNoStop [0]{.\EOS\space}%
\providecommand \EOS [0]{\spacefactor3000\relax}%
\providecommand \BibitemShut  [1]{\csname bibitem#1\endcsname}%
\let\auto@bib@innerbib\@empty
\bibitem [{\citenamefont {Pound}\ and\ \citenamefont {Rebka}(1960)}]{Pound_Rebka_1960_aparent_weight_photons}%
  \BibitemOpen
  \bibfield  {author} {\bibinfo {author} {\bibfnamefont {R.~V.}\ \bibnamefont {Pound}}\ and\ \bibinfo {author} {\bibfnamefont {G.~A.}\ \bibnamefont {Rebka}},\ }\href {https://doi.org/10.1103/PhysRevLett.4.337} {\bibfield  {journal} {\bibinfo  {journal} {Phys. Rev. Lett.}\ }\textbf {\bibinfo {volume} {4}},\ \bibinfo {pages} {337} (\bibinfo {year} {1960})}\BibitemShut {NoStop}%
\bibitem [{\citenamefont {Bertotti}\ \emph {et~al.}(2003)\citenamefont {Bertotti}, \citenamefont {Iess},\ and\ \citenamefont {Tortora}}]{bertotti_2003_test_GR}%
  \BibitemOpen
  \bibfield  {author} {\bibinfo {author} {\bibfnamefont {B.}~\bibnamefont {Bertotti}}, \bibinfo {author} {\bibfnamefont {L.}~\bibnamefont {Iess}},\ and\ \bibinfo {author} {\bibfnamefont {P.}~\bibnamefont {Tortora}},\ }\href {https://doi.org/10.1038/nature01997} {\bibfield  {journal} {\bibinfo  {journal} {Nature}\ }\textbf {\bibinfo {volume} {425}},\ \bibinfo {pages} {374} (\bibinfo {year} {2003})}\BibitemShut {NoStop}%
\bibitem [{\citenamefont {Everitt}\ \emph {et~al.}(2011)\citenamefont {Everitt} \emph {et~al.}}]{Everitt_2011_gravity_prove_B_test_GR}%
  \BibitemOpen
  \bibfield  {author} {\bibinfo {author} {\bibfnamefont {C.~W.~F.}\ \bibnamefont {Everitt}} \emph {et~al.},\ }\href {https://doi.org/10.1103/PhysRevLett.106.221101} {\bibfield  {journal} {\bibinfo  {journal} {Phys. Rev. Lett.}\ }\textbf {\bibinfo {volume} {106}},\ \bibinfo {pages} {221101} (\bibinfo {year} {2011})}\BibitemShut {NoStop}%
\bibitem [{\citenamefont {Abbott}\ \emph {et~al.}(2016)\citenamefont {Abbott} \emph {et~al.}}]{Abbott_2016_GW_binary_BH_merger}%
  \BibitemOpen
  \bibfield  {author} {\bibinfo {author} {\bibfnamefont {B.~P.}\ \bibnamefont {Abbott}} \emph {et~al.} (\bibinfo {collaboration} {LIGO Scientific Collaboration and Virgo Collaboration}),\ }\href {https://doi.org/10.1103/PhysRevLett.116.061102} {\bibfield  {journal} {\bibinfo  {journal} {Phys. Rev. Lett.}\ }\textbf {\bibinfo {volume} {116}},\ \bibinfo {pages} {061102} (\bibinfo {year} {2016})}\BibitemShut {NoStop}%
\bibitem [{\citenamefont {Akiyama}\ \emph {et~al.}(2019)\citenamefont {Akiyama} \emph {et~al.}}]{akiyama_2019_first_EHT_shadow}%
  \BibitemOpen
  \bibfield  {author} {\bibinfo {author} {\bibfnamefont {K.}~\bibnamefont {Akiyama}} \emph {et~al.} (\bibinfo {collaboration} {Event Horizon Telescope Collaboration}),\ }\href {https://doi.org/10.3847/2041-8213/ab0ec7} {\bibfield  {journal} {\bibinfo  {journal} {Astrophys. J. Lett.}\ }\textbf {\bibinfo {volume} {875}},\ \bibinfo {pages} {L1} (\bibinfo {year} {2019})}\BibitemShut {NoStop}%
\bibitem [{\citenamefont {{GRAVITY Collaboration}}(2020)}]{gravity_2020_detection}%
  \BibitemOpen
  \bibfield  {author} {\bibinfo {author} {\bibnamefont {{GRAVITY Collaboration}}},\ }\href {https://doi.org/10.1051/0004-6361/202037813} {\bibfield  {journal} {\bibinfo  {journal} {Astron. \& Astrophys.}\ }\textbf {\bibinfo {volume} {636}},\ \bibinfo {pages} {L5} (\bibinfo {year} {2020})}\BibitemShut {NoStop}%
\bibitem [{\citenamefont {Kramer}\ \emph {et~al.}(2021)\citenamefont {Kramer} \emph {et~al.}}]{Kramer_2021_strong_field_gravity_tests}%
  \BibitemOpen
  \bibfield  {author} {\bibinfo {author} {\bibfnamefont {M.}~\bibnamefont {Kramer}} \emph {et~al.},\ }\href {https://doi.org/10.1103/PhysRevX.11.041050} {\bibfield  {journal} {\bibinfo  {journal} {Phys. Rev. X}\ }\textbf {\bibinfo {volume} {11}},\ \bibinfo {pages} {041050} (\bibinfo {year} {2021})}\BibitemShut {NoStop}%
\bibitem [{\citenamefont {Akiyama}\ \emph {et~al.}(2022)\citenamefont {Akiyama} \emph {et~al.}}]{event_2022_first}%
  \BibitemOpen
  \bibfield  {author} {\bibinfo {author} {\bibfnamefont {K.}~\bibnamefont {Akiyama}} \emph {et~al.} (\bibinfo {collaboration} {Event Horizon Telescope Collaboration}),\ }\href {https://doi.org/10.3847/2041-8213/ac6756} {\bibfield  {journal} {\bibinfo  {journal} {Astrophys. J. Lett.}\ }\textbf {\bibinfo {volume} {930}},\ \bibinfo {pages} {L17} (\bibinfo {year} {2022})}\BibitemShut {NoStop}%
\bibitem [{\citenamefont {Abbott}\ \emph {et~al.}(2025)\citenamefont {Abbott} \emph {et~al.}}]{abbott_2025_tests}%
  \BibitemOpen
  \bibfield  {author} {\bibinfo {author} {\bibfnamefont {R.}~\bibnamefont {Abbott}} \emph {et~al.} (\bibinfo {collaboration} {LIGO Scientific Collaboration, Virgo Collaboration, and KAGRA Collaboration}),\ }\href {https://doi.org/10.1103/PhysRevD.112.084080} {\bibfield  {journal} {\bibinfo  {journal} {Phys. Rev. D}\ }\textbf {\bibinfo {volume} {112}},\ \bibinfo {pages} {084080} (\bibinfo {year} {2025})}\BibitemShut {NoStop}%
\bibitem [{\citenamefont {Capozziello}\ and\ \citenamefont {Faraoni}(2011)}]{Faraoni_beyond_einstein_gravity}%
  \BibitemOpen
  \bibfield  {author} {\bibinfo {author} {\bibfnamefont {S.}~\bibnamefont {Capozziello}}\ and\ \bibinfo {author} {\bibfnamefont {V.}~\bibnamefont {Faraoni}},\ }\href {https://doi.org/10.1007/978-94-007-0165-6} {\emph {\bibinfo {title} {Beyond Einstein Gravity: A Survey of Gravitational Theories for Cosmology and Astrophysics}}}\ (\bibinfo  {publisher} {Springer},\ \bibinfo {year} {2011})\BibitemShut {NoStop}%
\bibitem [{\citenamefont {Bambi}(2023)}]{Bambi_book}%
  \BibitemOpen
  \bibinfo {editor} {\bibfnamefont {C.}~\bibnamefont {Bambi}},\ ed.,\ \href {https://doi.org/10.1007/978-981-99-1596-5} {\emph {\bibinfo {title} {Regular Black Holes: Towards a New Paradigm of Gravitational Collapse}}}\ (\bibinfo  {publisher} {Springer},\ \bibinfo {year} {2023})\BibitemShut {NoStop}%
\bibitem [{\citenamefont {Hedrich}(2010)}]{Hedrich_QG_motivations}%
  \BibitemOpen
  \bibfield  {author} {\bibinfo {author} {\bibfnamefont {R.}~\bibnamefont {Hedrich}},\ }\href {https://doi.org/10.17877/DE290R-2065} {\bibfield  {journal} {\bibinfo  {journal} {Phys. Phil.}\ }\textbf {\bibinfo {volume} {2010}},\ \bibinfo {pages} {016} (\bibinfo {year} {2010})}\BibitemShut {NoStop}%
\bibitem [{\citenamefont {Bojowald}(2007)}]{Bojowald_Singularities_QG}%
  \BibitemOpen
  \bibfield  {author} {\bibinfo {author} {\bibfnamefont {M.}~\bibnamefont {Bojowald}},\ }\href {https://doi.org/10.1063/1.2752483} {\bibfield  {journal} {\bibinfo  {journal} {AIP Conf. Proc.}\ }\textbf {\bibinfo {volume} {910}},\ \bibinfo {pages} {294} (\bibinfo {year} {2007})}\BibitemShut {NoStop}%
\bibitem [{\citenamefont {Husain}\ and\ \citenamefont {Winkler}(2004)}]{Husain_singularity_resolution_in_QG}%
  \BibitemOpen
  \bibfield  {author} {\bibinfo {author} {\bibfnamefont {V.}~\bibnamefont {Husain}}\ and\ \bibinfo {author} {\bibfnamefont {O.}~\bibnamefont {Winkler}},\ }\href {https://doi.org/10.1103/PhysRevD.69.084016} {\bibfield  {journal} {\bibinfo  {journal} {Phys. Rev. D}\ }\textbf {\bibinfo {volume} {69}},\ \bibinfo {pages} {084016} (\bibinfo {year} {2004})}\BibitemShut {NoStop}%
\bibitem [{\citenamefont {Ay{\'o}n-Beato}\ and\ \citenamefont {Garc{\'i}a}(1998)}]{Ayon-Beato-1998}%
  \BibitemOpen
  \bibfield  {author} {\bibinfo {author} {\bibfnamefont {E.}~\bibnamefont {Ay{\'o}n-Beato}}\ and\ \bibinfo {author} {\bibfnamefont {A.}~\bibnamefont {Garc{\'i}a}},\ }\href {https://doi.org/10.1103/PhysRevLett.80.5056} {\bibfield  {journal} {\bibinfo  {journal} {Phys. Rev. Lett.}\ }\textbf {\bibinfo {volume} {80}},\ \bibinfo {pages} {5056} (\bibinfo {year} {1998})}\BibitemShut {NoStop}%
\bibitem [{\citenamefont {Ay{\'o}n-Beato}\ and\ \citenamefont {Garc{\'i}a}(1999)}]{Ayon-Beato-1999}%
  \BibitemOpen
  \bibfield  {author} {\bibinfo {author} {\bibfnamefont {E.}~\bibnamefont {Ay{\'o}n-Beato}}\ and\ \bibinfo {author} {\bibfnamefont {A.}~\bibnamefont {Garc{\'i}a}},\ }\href {https://doi.org/10.1016/S0370-2693(99)01038-2} {\bibfield  {journal} {\bibinfo  {journal} {Phys. Lett. B}\ }\textbf {\bibinfo {volume} {464}},\ \bibinfo {pages} {25} (\bibinfo {year} {1999})}\BibitemShut {NoStop}%
\bibitem [{\citenamefont {Ay{\'o}n-Beato}\ and\ \citenamefont {Garc{\'i}a}(2000)}]{Ayon-Beato-2000}%
  \BibitemOpen
  \bibfield  {author} {\bibinfo {author} {\bibfnamefont {E.}~\bibnamefont {Ay{\'o}n-Beato}}\ and\ \bibinfo {author} {\bibfnamefont {A.}~\bibnamefont {Garc{\'i}a}},\ }\href {https://doi.org/10.1016/S0370-2693(00)01125-4} {\bibfield  {journal} {\bibinfo  {journal} {Phys. Lett. B}\ }\textbf {\bibinfo {volume} {493}},\ \bibinfo {pages} {149} (\bibinfo {year} {2000})}\BibitemShut {NoStop}%
\bibitem [{\citenamefont {Bronnikov}(2001)}]{Bronnikov_2001}%
  \BibitemOpen
  \bibfield  {author} {\bibinfo {author} {\bibfnamefont {K.~A.}\ \bibnamefont {Bronnikov}},\ }\href {https://doi.org/10.1103/PhysRevD.63.044005} {\bibfield  {journal} {\bibinfo  {journal} {Phys. Rev. D}\ }\textbf {\bibinfo {volume} {63}},\ \bibinfo {pages} {044005} (\bibinfo {year} {2001})}\BibitemShut {NoStop}%
\bibitem [{\citenamefont {Dymnikova}(2004)}]{Dymnikova_2004}%
  \BibitemOpen
  \bibfield  {author} {\bibinfo {author} {\bibfnamefont {I.}~\bibnamefont {Dymnikova}},\ }\href {https://doi.org/10.1088/0264-9381/21/18/009} {\bibfield  {journal} {\bibinfo  {journal} {Class. Quant. Grav.}\ }\textbf {\bibinfo {volume} {21}},\ \bibinfo {pages} {4417} (\bibinfo {year} {2004})}\BibitemShut {NoStop}%
\bibitem [{\citenamefont {Ay{\'o}n-Beato}\ and\ \citenamefont {Garc{\'i}a}(2005)}]{Ayon-Beato-2005}%
  \BibitemOpen
  \bibfield  {author} {\bibinfo {author} {\bibfnamefont {E.}~\bibnamefont {Ay{\'o}n-Beato}}\ and\ \bibinfo {author} {\bibfnamefont {A.}~\bibnamefont {Garc{\'i}a}},\ }\href {https://doi.org/10.1007/s10714-005-0050-y} {\bibfield  {journal} {\bibinfo  {journal} {Gen. Rel. Grav.}\ }\textbf {\bibinfo {volume} {37}},\ \bibinfo {pages} {635} (\bibinfo {year} {2005})}\BibitemShut {NoStop}%
\bibitem [{\citenamefont {Balart}\ and\ \citenamefont {Vagenas}(2014)}]{BALART_2014}%
  \BibitemOpen
  \bibfield  {author} {\bibinfo {author} {\bibfnamefont {L.}~\bibnamefont {Balart}}\ and\ \bibinfo {author} {\bibfnamefont {E.~C.}\ \bibnamefont {Vagenas}},\ }\href {https://doi.org/10.1016/j.physletb.2014.01.024} {\bibfield  {journal} {\bibinfo  {journal} {Phys. Lett. B}\ }\textbf {\bibinfo {volume} {730}},\ \bibinfo {pages} {14} (\bibinfo {year} {2014})}\BibitemShut {NoStop}%
\bibitem [{\citenamefont {Fan}\ and\ \citenamefont {Wang}(2016)}]{Fan_Wang_2016}%
  \BibitemOpen
  \bibfield  {author} {\bibinfo {author} {\bibfnamefont {Z.-Y.}\ \bibnamefont {Fan}}\ and\ \bibinfo {author} {\bibfnamefont {X.}~\bibnamefont {Wang}},\ }\href {https://doi.org/10.1103/PhysRevD.94.124027} {\bibfield  {journal} {\bibinfo  {journal} {Phys. Rev. D}\ }\textbf {\bibinfo {volume} {94}},\ \bibinfo {pages} {124027} (\bibinfo {year} {2016})}\BibitemShut {NoStop}%
\bibitem [{\citenamefont {Bronnikov}(2018)}]{Bronnikov_2018}%
  \BibitemOpen
  \bibfield  {author} {\bibinfo {author} {\bibfnamefont {K.~A.}\ \bibnamefont {Bronnikov}},\ }\href {https://doi.org/10.1142/S0218271818410055} {\bibfield  {journal} {\bibinfo  {journal} {Int. J. Mod. Phys. D}\ }\textbf {\bibinfo {volume} {27}},\ \bibinfo {pages} {1841005} (\bibinfo {year} {2018})}\BibitemShut {NoStop}%
\bibitem [{\citenamefont {Li}\ and\ \citenamefont {L{\"u}}(2023)}]{Li_Lu_2023}%
  \BibitemOpen
  \bibfield  {author} {\bibinfo {author} {\bibfnamefont {Z.-C.}\ \bibnamefont {Li}}\ and\ \bibinfo {author} {\bibfnamefont {H.}~\bibnamefont {L{\"u}}},\ }\href {https://doi.org/10.1140/epjc/s10052-023-11908-x} {\bibfield  {journal} {\bibinfo  {journal} {Eur. Phys. J. C}\ }\textbf {\bibinfo {volume} {83}},\ \bibinfo {pages} {755} (\bibinfo {year} {2023})}\BibitemShut {NoStop}%
\bibitem [{\citenamefont {Bokuli{\'c}}\ \emph {et~al.}(2024)\citenamefont {Bokuli{\'c}}, \citenamefont {Franzin}, \citenamefont {Juri{\'c}},\ and\ \citenamefont {Smoli{\'c}}}]{BOKULIC_2024}%
  \BibitemOpen
  \bibfield  {author} {\bibinfo {author} {\bibfnamefont {A.}~\bibnamefont {Bokuli{\'c}}}, \bibinfo {author} {\bibfnamefont {E.}~\bibnamefont {Franzin}}, \bibinfo {author} {\bibfnamefont {T.}~\bibnamefont {Juri{\'c}}},\ and\ \bibinfo {author} {\bibfnamefont {I.}~\bibnamefont {Smoli{\'c}}},\ }\href {https://doi.org/10.1016/j.physletb.2024.138750} {\bibfield  {journal} {\bibinfo  {journal} {Phys. Lett. B}\ }\textbf {\bibinfo {volume} {854}},\ \bibinfo {pages} {138750} (\bibinfo {year} {2024})}\BibitemShut {NoStop}%
\bibitem [{\citenamefont {Bokuli{\ifmmode \acute{c}\else \'{c}\fi{}}}\ \emph {et~al.}(2026)\citenamefont {Bokuli{\ifmmode \acute{c}\else \'{c}\fi{}}}, \citenamefont {Juri{\ifmmode \acute{c}\else \'{c}\fi{}}},\ and\ \citenamefont {Smoli{\ifmmode \acute{c}\else \'{c}\fi{}}}}]{Bokulic_2026}%
  \BibitemOpen
  \bibfield  {author} {\bibinfo {author} {\bibfnamefont {A.}~\bibnamefont {Bokuli{\ifmmode \acute{c}\else \'{c}\fi{}}}}, \bibinfo {author} {\bibfnamefont {T.}~\bibnamefont {Juri{\ifmmode \acute{c}\else \'{c}\fi{}}}},\ and\ \bibinfo {author} {\bibfnamefont {I.}~\bibnamefont {Smoli{\ifmmode \acute{c}\else \'{c}\fi{}}}},\ }\href {https://doi.org/10.1103/z7gd-96ms} {\bibfield  {journal} {\bibinfo  {journal} {Phys. Rev. D}\ }\textbf {\bibinfo {volume} {113}},\ \bibinfo {pages} {024044} (\bibinfo {year} {2026})}\BibitemShut {NoStop}%
\bibitem [{\citenamefont {Bronnikov}\ and\ \citenamefont {Fabris}(2006)}]{Bronnikov_Fabris_2006}%
  \BibitemOpen
  \bibfield  {author} {\bibinfo {author} {\bibfnamefont {K.~A.}\ \bibnamefont {Bronnikov}}\ and\ \bibinfo {author} {\bibfnamefont {J.~C.}\ \bibnamefont {Fabris}},\ }\href {https://doi.org/10.1103/PhysRevLett.96.251101} {\bibfield  {journal} {\bibinfo  {journal} {Phys. Rev. Lett.}\ }\textbf {\bibinfo {volume} {96}},\ \bibinfo {pages} {251101} (\bibinfo {year} {2006})}\BibitemShut {NoStop}%
\bibitem [{\citenamefont {Karakasis}\ \emph {et~al.}(2023)\citenamefont {Karakasis}, \citenamefont {Mavromatos},\ and\ \citenamefont {Papantonopoulos}}]{Karakasis_2023_regular_compact_objects_scalar_hair}%
  \BibitemOpen
  \bibfield  {author} {\bibinfo {author} {\bibfnamefont {T.}~\bibnamefont {Karakasis}}, \bibinfo {author} {\bibfnamefont {N.~E.}\ \bibnamefont {Mavromatos}},\ and\ \bibinfo {author} {\bibfnamefont {E.}~\bibnamefont {Papantonopoulos}},\ }\href {https://doi.org/10.1103/PhysRevD.108.024001} {\bibfield  {journal} {\bibinfo  {journal} {Phys. Rev. D}\ }\textbf {\bibinfo {volume} {108}},\ \bibinfo {pages} {024001} (\bibinfo {year} {2023})}\BibitemShut {NoStop}%
\bibitem [{\citenamefont {Pereira}\ \emph {et~al.}(2024)\citenamefont {Pereira}, \citenamefont {Rodrigues}, \citenamefont {Fabris},\ and\ \citenamefont {Rodrigues}}]{Pereira_2024_k_essence_theories}%
  \BibitemOpen
  \bibfield  {author} {\bibinfo {author} {\bibfnamefont {C.~F.~S.}\ \bibnamefont {Pereira}}, \bibinfo {author} {\bibfnamefont {D.~C.}\ \bibnamefont {Rodrigues}}, \bibinfo {author} {\bibfnamefont {J.~C.}\ \bibnamefont {Fabris}},\ and\ \bibinfo {author} {\bibfnamefont {M.~E.}\ \bibnamefont {Rodrigues}},\ }\href {https://doi.org/10.1103/PhysRevD.109.044011} {\bibfield  {journal} {\bibinfo  {journal} {Phys. Rev. D}\ }\textbf {\bibinfo {volume} {109}},\ \bibinfo {pages} {044011} (\bibinfo {year} {2024})}\BibitemShut {NoStop}%
\bibitem [{\citenamefont {Parvez}\ and\ \citenamefont {Shankaranarayanan}(2026)}]{Parvez_2026_RBH_phantom_DBI_field}%
  \BibitemOpen
  \bibfield  {author} {\bibinfo {author} {\bibfnamefont {T.}~\bibnamefont {Parvez}}\ and\ \bibinfo {author} {\bibfnamefont {S.}~\bibnamefont {Shankaranarayanan}},\ }\href {https://doi.org/10.1103/118s-qpgy} {\bibfield  {journal} {\bibinfo  {journal} {Phys. Rev. D}\ }\textbf {\bibinfo {volume} {113}},\ \bibinfo {pages} {L101503} (\bibinfo {year} {2026})}\BibitemShut {NoStop}%
\bibitem [{\citenamefont {Bronnikov}\ and\ \citenamefont {Walia}(2022)}]{Bronnikov_Walia_2022_Field_sources_SV_spacetimes}%
  \BibitemOpen
  \bibfield  {author} {\bibinfo {author} {\bibfnamefont {K.~A.}\ \bibnamefont {Bronnikov}}\ and\ \bibinfo {author} {\bibfnamefont {R.~K.}\ \bibnamefont {Walia}},\ }\href {https://doi.org/10.1103/PhysRevD.105.044039} {\bibfield  {journal} {\bibinfo  {journal} {Phys. Rev. D}\ }\textbf {\bibinfo {volume} {105}},\ \bibinfo {pages} {044039} (\bibinfo {year} {2022})}\BibitemShut {NoStop}%
\bibitem [{\citenamefont {Ca{\~n}ate}(2022)}]{Pedro_Cañate_2022_RBH_phantom_field_NED_}%
  \BibitemOpen
  \bibfield  {author} {\bibinfo {author} {\bibfnamefont {P.}~\bibnamefont {Ca{\~n}ate}},\ }\href {https://doi.org/10.1103/PhysRevD.106.024031} {\bibfield  {journal} {\bibinfo  {journal} {Phys. Rev. D}\ }\textbf {\bibinfo {volume} {106}},\ \bibinfo {pages} {024031} (\bibinfo {year} {2022})}\BibitemShut {NoStop}%
\bibitem [{\citenamefont {Rodrigues}\ and\ \citenamefont {Silva}(2023)}]{Rodrigues_Silva_2023_phantom_field_NED}%
  \BibitemOpen
  \bibfield  {author} {\bibinfo {author} {\bibfnamefont {M.~E.}\ \bibnamefont {Rodrigues}}\ and\ \bibinfo {author} {\bibfnamefont {M.~V. d.~S.}\ \bibnamefont {Silva}},\ }\href {https://doi.org/10.1103/PhysRevD.107.044064} {\bibfield  {journal} {\bibinfo  {journal} {Phys. Rev. D}\ }\textbf {\bibinfo {volume} {107}},\ \bibinfo {pages} {044064} (\bibinfo {year} {2023})}\BibitemShut {NoStop}%
\bibitem [{\citenamefont {Li}\ and\ \citenamefont {L{\"u}}(2024)}]{Li_Lu_2024_RBH_Einstein_Maxwell_scalar_gravity}%
  \BibitemOpen
  \bibfield  {author} {\bibinfo {author} {\bibfnamefont {Z.-C.}\ \bibnamefont {Li}}\ and\ \bibinfo {author} {\bibfnamefont {H.}~\bibnamefont {L{\"u}}},\ }\href {https://doi.org/10.1103/PhysRevD.110.104046} {\bibfield  {journal} {\bibinfo  {journal} {Phys. Rev. D}\ }\textbf {\bibinfo {volume} {110}},\ \bibinfo {pages} {104046} (\bibinfo {year} {2024})}\BibitemShut {NoStop}%
\bibitem [{\citenamefont {Pereira}\ \emph {et~al.}(2025)\citenamefont {Pereira}, \citenamefont {Rodrigues}, \citenamefont {Silva}, \citenamefont {Fabris}, \citenamefont {Rodrigues},\ and\ \citenamefont {Belich}}]{Pereira_2025_RBH_noncanonical_scalar_NED}%
  \BibitemOpen
  \bibfield  {author} {\bibinfo {author} {\bibfnamefont {C.~F.~S.}\ \bibnamefont {Pereira}}, \bibinfo {author} {\bibfnamefont {D.~C.}\ \bibnamefont {Rodrigues}}, \bibinfo {author} {\bibfnamefont {M.~V. d.~S.}\ \bibnamefont {Silva}}, \bibinfo {author} {\bibfnamefont {J.~C.}\ \bibnamefont {Fabris}}, \bibinfo {author} {\bibfnamefont {M.~E.}\ \bibnamefont {Rodrigues}},\ and\ \bibinfo {author} {\bibfnamefont {H.}~\bibnamefont {Belich}},\ }\href {https://doi.org/10.1103/PhysRevD.111.084025} {\bibfield  {journal} {\bibinfo  {journal} {Phys. Rev. D}\ }\textbf {\bibinfo {volume} {111}},\ \bibinfo {pages} {084025} (\bibinfo {year} {2025})}\BibitemShut {NoStop}%
\bibitem [{\citenamefont {Cordeiro}\ \emph {et~al.}(2026)\citenamefont {Cordeiro}, \citenamefont {Junior}, \citenamefont {Junior}, \citenamefont {Lobo}, \citenamefont {Ramos}, \citenamefont {Rodrigues}, \citenamefont {{Dias da Silva}},\ and\ \citenamefont {Vieira}}]{Cordeiro_2026_scalar_scalar_coupled_electrodynamics}%
  \BibitemOpen
  \bibfield  {author} {\bibinfo {author} {\bibfnamefont {D.~S.~J.}\ \bibnamefont {Cordeiro}}, \bibinfo {author} {\bibfnamefont {E.~L.~B.}\ \bibnamefont {Junior}}, \bibinfo {author} {\bibfnamefont {J.~T. S.~S.}\ \bibnamefont {Junior}}, \bibinfo {author} {\bibfnamefont {F.~S.~N.}\ \bibnamefont {Lobo}}, \bibinfo {author} {\bibfnamefont {J.~A.~A.}\ \bibnamefont {Ramos}}, \bibinfo {author} {\bibfnamefont {M.~E.}\ \bibnamefont {Rodrigues}}, \bibinfo {author} {\bibfnamefont {L.~F.}\ \bibnamefont {{Dias da Silva}}},\ and\ \bibinfo {author} {\bibfnamefont {H.~A.}\ \bibnamefont {Vieira}},\ }\href {https://doi.org/10.1088/1475-7516/2026/01/058} {\bibfield  {journal} {\bibinfo  {journal} {{JCAP}}\ }\textbf {\bibinfo {volume} {01}},\ \bibinfo {pages} {058} (\bibinfo {year} {2026})}\BibitemShut {NoStop}%
\bibitem [{\citenamefont {Lobo}\ and\ \citenamefont {Rodrigues}(2026)}]{lobo_2026_black_bounce_solutions_self_interacting}%
  \BibitemOpen
  \bibfield  {author} {\bibinfo {author} {\bibfnamefont {F.~S.~N.}\ \bibnamefont {Lobo}}\ and\ \bibinfo {author} {\bibfnamefont {M.~E.}\ \bibnamefont {Rodrigues}},\ }\href {https://arxiv.org/abs/2606.05508} {\bibinfo {title} {Black bounce solutions from a self-interacting 3-form field in general relativity}} (\bibinfo {year} {2026}),\ \Eprint {https://arxiv.org/abs/2606.05508} {arXiv:2606.05508 [gr-qc]} \BibitemShut {NoStop}%
\bibitem [{\citenamefont {Dymnikova}(1992)}]{Dymnikova-1992}%
  \BibitemOpen
  \bibfield  {author} {\bibinfo {author} {\bibfnamefont {I.}~\bibnamefont {Dymnikova}},\ }\href {https://doi.org/10.1007/BF00760226} {\bibfield  {journal} {\bibinfo  {journal} {Gen. Rel. Grav.}\ }\textbf {\bibinfo {volume} {24}},\ \bibinfo {pages} {235} (\bibinfo {year} {1992})}\BibitemShut {NoStop}%
\bibitem [{\citenamefont {Dymnikova}(2002)}]{Dymnikova_2002_Cosmological_term_source_mass}%
  \BibitemOpen
  \bibfield  {author} {\bibinfo {author} {\bibfnamefont {I.}~\bibnamefont {Dymnikova}},\ }\href {https://doi.org/10.1088/0264-9381/19/4/306} {\bibfield  {journal} {\bibinfo  {journal} {Class. Quant. Grav.}\ }\textbf {\bibinfo {volume} {19}},\ \bibinfo {pages} {725} (\bibinfo {year} {2002})}\BibitemShut {NoStop}%
\bibitem [{\citenamefont {Mbonye}\ and\ \citenamefont {Kazanas}(2005)}]{Mbonye_Kazanas_2005_RBH_end_product_gravitational_collapse}%
  \BibitemOpen
  \bibfield  {author} {\bibinfo {author} {\bibfnamefont {M.~R.}\ \bibnamefont {Mbonye}}\ and\ \bibinfo {author} {\bibfnamefont {D.}~\bibnamefont {Kazanas}},\ }\href {https://doi.org/10.1103/PhysRevD.72.024016} {\bibfield  {journal} {\bibinfo  {journal} {Phys. Rev. D}\ }\textbf {\bibinfo {volume} {72}},\ \bibinfo {pages} {024016} (\bibinfo {year} {2005})}\BibitemShut {NoStop}%
\bibitem [{\citenamefont {Hayward}(2006)}]{Hayward:2005_original_paper}%
  \BibitemOpen
  \bibfield  {author} {\bibinfo {author} {\bibfnamefont {S.~A.}\ \bibnamefont {Hayward}},\ }\href {https://doi.org/10.1103/PhysRevLett.96.031103} {\bibfield  {journal} {\bibinfo  {journal} {Phys. Rev. Lett.}\ }\textbf {\bibinfo {volume} {96}},\ \bibinfo {pages} {031103} (\bibinfo {year} {2006})}\BibitemShut {NoStop}%
\bibitem [{\citenamefont {Santos}(2024)}]{santos_2024_RBH_Kiseleve_anisotropic_fluid}%
  \BibitemOpen
  \bibfield  {author} {\bibinfo {author} {\bibfnamefont {L.~C.~N.}\ \bibnamefont {Santos}},\ }\href {https://doi.org/10.1140/epjc/s10052-024-13664-y} {\bibfield  {journal} {\bibinfo  {journal} {Eur. Phys. J. C}\ }\textbf {\bibinfo {volume} {84}},\ \bibinfo {pages} {1318} (\bibinfo {year} {2024})}\BibitemShut {NoStop}%
\bibitem [{\citenamefont {Firouzjahi}(2026)}]{Firouzjahi_2026_RBH_anisotropic_source_Hydrodynamic_EoS}%
  \BibitemOpen
  \bibfield  {author} {\bibinfo {author} {\bibfnamefont {H.}~\bibnamefont {Firouzjahi}},\ }\href {https://doi.org/10.1103/v97v-2z4h} {\bibfield  {journal} {\bibinfo  {journal} {Phys. Rev. D}\ }\textbf {\bibinfo {volume} {114}},\ \bibinfo {pages} {084002} (\bibinfo {year} {2026})}\BibitemShut {NoStop}%
\bibitem [{\citenamefont {Rodrigues}\ \emph {et~al.}(2016)\citenamefont {Rodrigues}, \citenamefont {Fabris}, \citenamefont {Junior},\ and\ \citenamefont {Marques}}]{rodrigues_2016_generalisation_RBH_fR}%
  \BibitemOpen
  \bibfield  {author} {\bibinfo {author} {\bibfnamefont {M.~E.}\ \bibnamefont {Rodrigues}}, \bibinfo {author} {\bibfnamefont {J.~C.}\ \bibnamefont {Fabris}}, \bibinfo {author} {\bibfnamefont {E.~L.~B.}\ \bibnamefont {Junior}},\ and\ \bibinfo {author} {\bibfnamefont {G.~T.}\ \bibnamefont {Marques}},\ }\href {https://doi.org/10.1140/epjc/s10052-016-4085-x} {\bibfield  {journal} {\bibinfo  {journal} {Eur. Phys. J. C}\ }\textbf {\bibinfo {volume} {76}},\ \bibinfo {pages} {250} (\bibinfo {year} {2016})}\BibitemShut {NoStop}%
\bibitem [{\citenamefont {de~S.~Silva}\ and\ \citenamefont {Rodrigues}(2018)}]{de_Silva_2018_RBH_fG_gravity}%
  \BibitemOpen
  \bibfield  {author} {\bibinfo {author} {\bibfnamefont {M.~V.}\ \bibnamefont {de~S.~Silva}}\ and\ \bibinfo {author} {\bibfnamefont {M.~E.}\ \bibnamefont {Rodrigues}},\ }\href {https://doi.org/10.1140/epjc/s10052-018-6122-4} {\bibfield  {journal} {\bibinfo  {journal} {Eur. Phys. J. C}\ }\textbf {\bibinfo {volume} {78}},\ \bibinfo {pages} {638} (\bibinfo {year} {2018})}\BibitemShut {NoStop}%
\bibitem [{\citenamefont {Bueno}\ \emph {et~al.}(2025)\citenamefont {Bueno}, \citenamefont {Cano},\ and\ \citenamefont {Hennigar}}]{Bueno_RBH_pure_gravity}%
  \BibitemOpen
  \bibfield  {author} {\bibinfo {author} {\bibfnamefont {P.}~\bibnamefont {Bueno}}, \bibinfo {author} {\bibfnamefont {P.~A.}\ \bibnamefont {Cano}},\ and\ \bibinfo {author} {\bibfnamefont {R.~A.}\ \bibnamefont {Hennigar}},\ }\href {https://doi.org/10.1016/j.physletb.2025.139260} {\bibfield  {journal} {\bibinfo  {journal} {Phys. Lett. B}\ }\textbf {\bibinfo {volume} {861}},\ \bibinfo {pages} {139260} (\bibinfo {year} {2025})}\BibitemShut {NoStop}%
\bibitem [{\citenamefont {Bueno}\ \emph {et~al.}(2026)\citenamefont {Bueno}, \citenamefont {Cano}, \citenamefont {Hennigar},\ and\ \citenamefont {Murcia}}]{Bueno_RBH_4D}%
  \BibitemOpen
  \bibfield  {author} {\bibinfo {author} {\bibfnamefont {P.}~\bibnamefont {Bueno}}, \bibinfo {author} {\bibfnamefont {P.~A.}\ \bibnamefont {Cano}}, \bibinfo {author} {\bibfnamefont {R.~A.}\ \bibnamefont {Hennigar}},\ and\ \bibinfo {author} {\bibfnamefont {{\'A}.~J.}\ \bibnamefont {Murcia}},\ }\href {https://doi.org/10.1103/8f3j-zcxh} {\bibfield  {journal} {\bibinfo  {journal} {Phys. Rev. D}\ }\textbf {\bibinfo {volume} {113}},\ \bibinfo {pages} {024019} (\bibinfo {year} {2026})}\BibitemShut {NoStop}%
\bibitem [{\citenamefont {Olmo}\ \emph {et~al.}(2014)\citenamefont {Olmo}, \citenamefont {Rubiera-Garcia},\ and\ \citenamefont {Sanchis-Alepuz}}]{olmo_2014_geonic_BH}%
  \BibitemOpen
  \bibfield  {author} {\bibinfo {author} {\bibfnamefont {G.~J.}\ \bibnamefont {Olmo}}, \bibinfo {author} {\bibfnamefont {D.}~\bibnamefont {Rubiera-Garcia}},\ and\ \bibinfo {author} {\bibfnamefont {H.}~\bibnamefont {Sanchis-Alepuz}},\ }\href {https://doi.org/10.1140/epjc/s10052-014-2804-8} {\bibfield  {journal} {\bibinfo  {journal} {Eur. Phys. J. C}\ }\textbf {\bibinfo {volume} {74}},\ \bibinfo {pages} {2804} (\bibinfo {year} {2014})}\BibitemShut {NoStop}%
\bibitem [{\citenamefont {Bambi}\ \emph {et~al.}(2016)\citenamefont {Bambi}, \citenamefont {Cardenas-Avendano}, \citenamefont {Olmo},\ and\ \citenamefont {Rubiera-Garcia}}]{Bambi_wormholes_nonsingular_spacetimes_Platini}%
  \BibitemOpen
  \bibfield  {author} {\bibinfo {author} {\bibfnamefont {C.}~\bibnamefont {Bambi}}, \bibinfo {author} {\bibfnamefont {A.}~\bibnamefont {Cardenas-Avendano}}, \bibinfo {author} {\bibfnamefont {G.~J.}\ \bibnamefont {Olmo}},\ and\ \bibinfo {author} {\bibfnamefont {D.}~\bibnamefont {Rubiera-Garcia}},\ }\href {https://doi.org/10.1103/PhysRevD.93.064016} {\bibfield  {journal} {\bibinfo  {journal} {Phys. Rev. D}\ }\textbf {\bibinfo {volume} {93}},\ \bibinfo {pages} {064016} (\bibinfo {year} {2016})}\BibitemShut {NoStop}%
\bibitem [{\citenamefont {Olmo}\ and\ \citenamefont {Rubiera-Garcia}(2023)}]{Olmo_Palatini_2022}%
  \BibitemOpen
  \bibfield  {author} {\bibinfo {author} {\bibfnamefont {G.~J.}\ \bibnamefont {Olmo}}\ and\ \bibinfo {author} {\bibfnamefont {D.}~\bibnamefont {Rubiera-Garcia}},\ }in\ \href {https://doi.org/10.1007/978-981-99-1596-5_6} {\emph {\bibinfo {booktitle} {Regular Black Holes: Towards a New Paradigm of Gravitational Collapse}}}\ (\bibinfo  {publisher} {Springer},\ \bibinfo {year} {2023})\ pp.\ \bibinfo {pages} {185--233}\BibitemShut {NoStop}%
\bibitem [{\citenamefont {Junior}\ \emph {et~al.}(2015)\citenamefont {Junior}, \citenamefont {Rodrigues},\ and\ \citenamefont {Houndjo}}]{junior_2015_RBH_fT}%
  \BibitemOpen
  \bibfield  {author} {\bibinfo {author} {\bibfnamefont {E.~L.~B.}\ \bibnamefont {Junior}}, \bibinfo {author} {\bibfnamefont {M.~E.}\ \bibnamefont {Rodrigues}},\ and\ \bibinfo {author} {\bibfnamefont {M.~J.~S.}\ \bibnamefont {Houndjo}},\ }\href {https://doi.org/10.1088/1475-7516/2015/10/060} {\bibfield  {journal} {\bibinfo  {journal} {{JCAP}}\ }\textbf {\bibinfo {volume} {10}},\ \bibinfo {pages} {060} (\bibinfo {year} {2015})}\BibitemShut {NoStop}%
\bibitem [{\citenamefont {Junior}\ and\ \citenamefont {Rodrigues}(2023)}]{Junior_2023_RBH_fQ}%
  \BibitemOpen
  \bibfield  {author} {\bibinfo {author} {\bibfnamefont {J.~T. S.~S.}\ \bibnamefont {Junior}}\ and\ \bibinfo {author} {\bibfnamefont {M.~E.}\ \bibnamefont {Rodrigues}},\ }\href {https://doi.org/10.1140/epjc/s10052-023-11660-2} {\bibfield  {journal} {\bibinfo  {journal} {Eur. Phys. J. C}\ }\textbf {\bibinfo {volume} {83}},\ \bibinfo {pages} {475} (\bibinfo {year} {2023})}\BibitemShut {NoStop}%
\bibitem [{\citenamefont {Junior}\ \emph {et~al.}(2024)\citenamefont {Junior}, \citenamefont {Lobo},\ and\ \citenamefont {Rodrigues}}]{junior_2024_RBH_fQBQ}%
  \BibitemOpen
  \bibfield  {author} {\bibinfo {author} {\bibfnamefont {J.~T. S.~S.}\ \bibnamefont {Junior}}, \bibinfo {author} {\bibfnamefont {F.~S.~N.}\ \bibnamefont {Lobo}},\ and\ \bibinfo {author} {\bibfnamefont {M.~E.}\ \bibnamefont {Rodrigues}},\ }\href {https://doi.org/10.1140/epjc/s10052-024-12696-8} {\bibfield  {journal} {\bibinfo  {journal} {Eur. Phys. J. C}\ }\textbf {\bibinfo {volume} {84}},\ \bibinfo {pages} {332} (\bibinfo {year} {2024})}\BibitemShut {NoStop}%
\bibitem [{\citenamefont {Babichev}\ \emph {et~al.}(2020)\citenamefont {Babichev}, \citenamefont {Charmousis}, \citenamefont {Cisterna},\ and\ \citenamefont {Hassaine}}]{babichev_2020_RBH_dhost_theories}%
  \BibitemOpen
  \bibfield  {author} {\bibinfo {author} {\bibfnamefont {E.}~\bibnamefont {Babichev}}, \bibinfo {author} {\bibfnamefont {C.}~\bibnamefont {Charmousis}}, \bibinfo {author} {\bibfnamefont {A.}~\bibnamefont {Cisterna}},\ and\ \bibinfo {author} {\bibfnamefont {M.}~\bibnamefont {Hassaine}},\ }\href {https://doi.org/10.1088/1475-7516/2020/06/049} {\bibfield  {journal} {\bibinfo  {journal} {{JCAP}}\ }\textbf {\bibinfo {volume} {06}},\ \bibinfo {pages} {049} (\bibinfo {year} {2020})}\BibitemShut {NoStop}%
\bibitem [{\citenamefont {Baake}\ \emph {et~al.}(2021)\citenamefont {Baake}, \citenamefont {Charmousis}, \citenamefont {Hassaine},\ and\ \citenamefont {{San Juan}}}]{baake_2021_RBH_dhost_theories}%
  \BibitemOpen
  \bibfield  {author} {\bibinfo {author} {\bibfnamefont {O.}~\bibnamefont {Baake}}, \bibinfo {author} {\bibfnamefont {C.}~\bibnamefont {Charmousis}}, \bibinfo {author} {\bibfnamefont {M.}~\bibnamefont {Hassaine}},\ and\ \bibinfo {author} {\bibfnamefont {M.}~\bibnamefont {{San Juan}}},\ }\href {https://doi.org/10.1088/1475-7516/2021/06/021} {\bibfield  {journal} {\bibinfo  {journal} {{JCAP}}\ }\textbf {\bibinfo {volume} {06}},\ \bibinfo {pages} {021} (\bibinfo {year} {2021})}\BibitemShut {NoStop}%
\bibitem [{\citenamefont {Bronnikov}\ \emph {et~al.}(2023)\citenamefont {Bronnikov}, \citenamefont {Badalov},\ and\ \citenamefont {Ibadov}}]{bronnikov_2023_arbitrary_scalar_tensor}%
  \BibitemOpen
  \bibfield  {author} {\bibinfo {author} {\bibfnamefont {K.~A.}\ \bibnamefont {Bronnikov}}, \bibinfo {author} {\bibfnamefont {K.}~\bibnamefont {Badalov}},\ and\ \bibinfo {author} {\bibfnamefont {R.}~\bibnamefont {Ibadov}},\ }\href {https://doi.org/10.1134/S0202289323010036} {\bibfield  {journal} {\bibinfo  {journal} {Grav. Cosmol.}\ }\textbf {\bibinfo {volume} {29}},\ \bibinfo {pages} {43} (\bibinfo {year} {2023})}\BibitemShut {NoStop}%
\bibitem [{\citenamefont {Simpson}\ and\ \citenamefont {Visser}(2019)}]{Simpson--Visser_original_paper_2018}%
  \BibitemOpen
  \bibfield  {author} {\bibinfo {author} {\bibfnamefont {A.}~\bibnamefont {Simpson}}\ and\ \bibinfo {author} {\bibfnamefont {M.}~\bibnamefont {Visser}},\ }\href {https://doi.org/10.1088/1475-7516/2019/02/042} {\bibfield  {journal} {\bibinfo  {journal} {{JCAP}}\ }\textbf {\bibinfo {volume} {02}},\ \bibinfo {pages} {042} (\bibinfo {year} {2019})}\BibitemShut {NoStop}%
\bibitem [{\citenamefont {Giesel}\ \emph {et~al.}(2025)\citenamefont {Giesel}, \citenamefont {Liu}, \citenamefont {Singh},\ and\ \citenamefont {Weigl}}]{Giesel_2025_geometry_first_mimetic_gravity}%
  \BibitemOpen
  \bibfield  {author} {\bibinfo {author} {\bibfnamefont {K.}~\bibnamefont {Giesel}}, \bibinfo {author} {\bibfnamefont {H.}~\bibnamefont {Liu}}, \bibinfo {author} {\bibfnamefont {P.}~\bibnamefont {Singh}},\ and\ \bibinfo {author} {\bibfnamefont {S.}~\bibnamefont {Weigl}},\ }\href {https://doi.org/10.1103/PhysRevD.111.064064} {\bibfield  {journal} {\bibinfo  {journal} {Phys. Rev. D}\ }\textbf {\bibinfo {volume} {111}},\ \bibinfo {pages} {064064} (\bibinfo {year} {2025})}\BibitemShut {NoStop}%
\bibitem [{\citenamefont {Mazza}(2026)}]{mazza_2026_gravity_firsr_blackbouncestraversablewormholes}%
  \BibitemOpen
  \bibfield  {author} {\bibinfo {author} {\bibfnamefont {J.}~\bibnamefont {Mazza}},\ }\href {https://arxiv.org/abs/2608.02771} {\bibinfo {title} {Black bounces to traversable wormholes from pure gravity in four and higher dimensions}} (\bibinfo {year} {2026}),\ \Eprint {https://arxiv.org/abs/2608.02771} {arXiv:2608.02771 [gr-qc]} \BibitemShut {NoStop}%
\bibitem [{\citenamefont {Suvorov}(2021)}]{suvorov2021inverse}%
  \BibitemOpen
  \bibfield  {author} {\bibinfo {author} {\bibfnamefont {A.~G.}\ \bibnamefont {Suvorov}},\ }\href {https://doi.org/10.1007/s10714-020-02779-8} {\bibfield  {journal} {\bibinfo  {journal} {Gen. Rel. Grav.}\ }\textbf {\bibinfo {volume} {53}},\ \bibinfo {eid} {6} (\bibinfo {year} {2021})}\BibitemShut {NoStop}%
\bibitem [{\citenamefont {Hwang}\ and\ \citenamefont {Noh}(2002)}]{Hwang:2002}%
  \BibitemOpen
  \bibfield  {author} {\bibinfo {author} {\bibfnamefont {J.-c.}\ \bibnamefont {Hwang}}\ and\ \bibinfo {author} {\bibfnamefont {H.}~\bibnamefont {Noh}},\ }\href {https://doi.org/10.1103/PhysRevD.66.084009} {\bibfield  {journal} {\bibinfo  {journal} {Phys. Rev. D}\ }\textbf {\bibinfo {volume} {66}},\ \bibinfo {pages} {084009} (\bibinfo {year} {2002})}\BibitemShut {NoStop}%
\bibitem [{\citenamefont {Hwang}\ and\ \citenamefont {Noh}(2005)}]{Hwang:2005}%
  \BibitemOpen
  \bibfield  {author} {\bibinfo {author} {\bibfnamefont {J.-c.}\ \bibnamefont {Hwang}}\ and\ \bibinfo {author} {\bibfnamefont {H.}~\bibnamefont {Noh}},\ }\href {https://doi.org/10.1103/PhysRevD.71.063536} {\bibfield  {journal} {\bibinfo  {journal} {Phys. Rev. D}\ }\textbf {\bibinfo {volume} {71}},\ \bibinfo {pages} {063536} (\bibinfo {year} {2005})}\BibitemShut {NoStop}%
\bibitem [{\citenamefont {Suvorov}\ and\ \citenamefont {V{\"o}lkel}(2021)}]{suvorov2021rezzolla}%
  \BibitemOpen
  \bibfield  {author} {\bibinfo {author} {\bibfnamefont {A.~G.}\ \bibnamefont {Suvorov}}\ and\ \bibinfo {author} {\bibfnamefont {S.~H.}\ \bibnamefont {V{\"o}lkel}},\ }\href {https://doi.org/10.1103/PhysRevD.103.044027} {\bibfield  {journal} {\bibinfo  {journal} {Phys. Rev. D}\ }\textbf {\bibinfo {volume} {103}},\ \bibinfo {pages} {044027} (\bibinfo {year} {2021})}\BibitemShut {NoStop}%
\bibitem [{\citenamefont {Brans}\ and\ \citenamefont {Dicke}(1961)}]{Brans_Dicke_paper_1961}%
  \BibitemOpen
  \bibfield  {author} {\bibinfo {author} {\bibfnamefont {C.}~\bibnamefont {Brans}}\ and\ \bibinfo {author} {\bibfnamefont {R.~H.}\ \bibnamefont {Dicke}},\ }\href {https://doi.org/10.1103/PhysRev.124.925} {\bibfield  {journal} {\bibinfo  {journal} {Phys. Rev.}\ }\textbf {\bibinfo {volume} {124}},\ \bibinfo {pages} {925} (\bibinfo {year} {1961})}\BibitemShut {NoStop}%
\bibitem [{\citenamefont {Santiago}\ and\ \citenamefont {Silbergleit}(2000)}]{Santiago_On_the_energy_momentum_tensor_scalar_tensor_theories_1999}%
  \BibitemOpen
  \bibfield  {author} {\bibinfo {author} {\bibfnamefont {D.~I.}\ \bibnamefont {Santiago}}\ and\ \bibinfo {author} {\bibfnamefont {A.~S.}\ \bibnamefont {Silbergleit}},\ }\href {https://doi.org/10.1023/A:1001902715613} {\bibfield  {journal} {\bibinfo  {journal} {Gen. Rel. Grav.}\ }\textbf {\bibinfo {volume} {32}},\ \bibinfo {pages} {565} (\bibinfo {year} {2000})}\BibitemShut {NoStop}%
\bibitem [{\citenamefont {Liebling}\ and\ \citenamefont {Palenzuela}(2023)}]{liebling2023dynamical}%
  \BibitemOpen
  \bibfield  {author} {\bibinfo {author} {\bibfnamefont {S.~L.}\ \bibnamefont {Liebling}}\ and\ \bibinfo {author} {\bibfnamefont {C.}~\bibnamefont {Palenzuela}},\ }\href {https://doi.org/10.1007/s41114-023-00043-4} {\bibfield  {journal} {\bibinfo  {journal} {Living Rev. Rel.}\ }\textbf {\bibinfo {volume} {26}},\ \bibinfo {pages} {1} (\bibinfo {year} {2023})}\BibitemShut {NoStop}%
\end{thebibliography}%

\end{document}